\documentclass[12pt,a4paper]{article}

\usepackage{algorithm}
\usepackage{algpseudocode}
\usepackage{geometry}
\newcommand{\beqnn}{\begin{equation*}}
\newcommand{\eeqnn}{\end{equation*}}
\usepackage{hyperref}
\usepackage{braket}
\usepackage{amsmath}
\usepackage[utf8]{inputenc}
\usepackage[T1]{fontenc}
\RequirePackage{amsmath,amssymb}
\RequirePackage{mathrsfs}
\RequirePackage{amsfonts,bm}

\usepackage{array}     
\RequirePackage{dsfont}
\RequirePackage{braket}
\RequirePackage{tabularx}
\usepackage{multirow}
\RequirePackage{nicefrac}
\RequirePackage{graphicx}
\RequirePackage{booktabs}
\RequirePackage{colortbl}
\RequirePackage{xcolor}
\RequirePackage[symbol]{footmisc}
\usepackage{mathtools}
\usepackage{longtable}
\usepackage{comment}
\usepackage{blkarray}
\usepackage{float}
\usepackage{rotating}
\usepackage{hhline}
\usepackage{tikz}
\usepackage{multirow}
\usepackage[section]{placeins}
\usepackage[natbib=true,maxbibnames=99,giveninits=true,sorting=none]{biblatex}
\def\beqn{\begin{eqnarray}}
\def\eeqn{\end{eqnarray}}

\usepackage{empheq}
\usepackage[most]{tcolorbox}
\usepackage{blkarray}
\newtcbox{\mymath}[1][]{%
    nobeforeafter, math upper, tcbox raise base,
    enhanced, colframe=blue!30!black,
    colback=blue!30, boxrule=1pt,
    #1}
\title{Towards Viable QCD Axions \\ \medskip
in Free Fermionic Heterotic String Models}

\author{
Eman Basaad \footnote{E-mail: ebasaad@liverpool.ac.uk},
Luke A. Detraux \footnote{E-mail: ldetraux@liverpool.ac.uk},
Alon E. Faraggi \footnote{E-mail: alon.faraggi@liverpool.ac.uk}
\\[1em]
\normalsize
Department of Mathematical Sciences,  \\
\normalsize University of Liverpool, Liverpool L69 7ZL, United Kingdom}

\date{5 November 2026}

\begin{document}
\maketitle
\begin{abstract}
We investigate three classes of axions arising in Standard--like heterotic string models constructed within the free fermionic formulation and assess their viability as Peccei--Quinn axion candidates. The model--independent axion has a decay constant set by the string scale, typically several orders of magnitude above the phenomenologically preferred range. Our analysis of the FNY model shows that axions associated with anomalous gauge symmetries have decay constants determined by the high Fayet--Iliopoulos symmetry-breaking scale, while those arising from global symmetries may acquire substantial non-perturbative masses through hidden-sector gauge dynamics. Motivated by these limitations, we classify the allowed non-enhanced hidden-sector gauge groups and present a model with hidden gauge symmetry $SU(2)_H^4 \times U(1)^4$. In this model, we identify a candidate Peccei--Quinn symmetry with vanishing mixed anomalies involving the hidden non-Abelian gauge factors, potentially mitigating harmful, non-perturbative contributions to the axion potential from hidden-sector gauge dynamics. We further identify a gauge-neutral scalar charged under a residual global $U(1)$ symmetry, providing a candidate for spontaneous Peccei--Quinn symmetry breaking at an intermediate scale. However, the mechanism responsible for stabilising the required vacuum expectation value remains an open question. Our results provide a promising route towards identifying phenomenologically viable string models capable of accommodating QCD axions.
\end{abstract}
\smallskip
\section{Introduction}

The Standard Model (SM) of particle physics accounts for all subatomic observational phenomena to date, while gravitational phenomena are in good agreement with Einstein's General Relativity. 
The strong CP problem and the insufficient amount of luminous matter
are among the persistent puzzles that challenge our leading theories. Axions were introduced to solve the strong CP problem 
\cite{CPProblem:CP, Wilczek:1977pj, Weinberg:1977ma}
and fortuitously give rise to a dark matter candidate
\cite{Preskill:1982cy, Abbott:1982af, Dine:1982ah}. 
It is therefore not surprising that the proposal of axions has given rise to strenuous experimental efforts to detect their presence 
(for review and references see {\it e.g.} \cite{Graham:2015ouw}).
Existence of axionic states in string theory that may provide
a solution to the strong CP problem has also been of 
substantial interest \cite{Choi:1985bz, Svrcek:2006yi}. 

String theory provides the leading contemporary theoretical 
framework to study the synthesis of the Standard Model with gravity.
Its internal consistency conditions dictate the existence of
the gauge, matter and Higgs states that are the bedrock 
of the Standard Model. The heterotic--string \cite{heterotic}
is particularly compelling
because it accommodates the Standard Model chiral spectrum and 
its embedding in Grand Unified Theories. 
The observation that string constructions 
can accommodate the Grand Unified Theory structures 
that are motivated by the data of the Standard Model 
gauge and matter multiplets opened the era of string 
phenomenology \cite{CHSW}. 

The heterotic--string models in the free fermionic formulation 
\cite{ABK, KLT} provide benchmark models to explore how the Standard Model may arise from a fundamental theory of quantum gravity. 
Early constructions corresponded to isolated examples with
$SU(5)\times U(1)$ \cite{fsu5},
$SO(6)\times SO(4)$ \cite{alr},
$SU(3)\times SU(2)\times U(1)^2$ 
\cite{Faraggi:Standard_Like, FARAGGI_SL_NEW, CLEAVER1999135} and
$SU(3)\times U(1)\times SU(2)^2$ \cite{lrs},
unbroken subgroups of $SO(10)$.
Systematic and progressive classification methodology then ensued. 
Initially, classification efforts focused on models with an unbroken $SO(10)$ subgroup and solely
with respect to spinorial and anti--spinorial $SO(10)$
representations \cite{nooij}. This was subsequently extended 
to include vectorial $SO(10)$ representations 
\cite{FKR1}, leading to the discovery of Spinor--Vector duality
\cite{FKR2}. Subsequent steps expanded the classification 
to vacua with unbroken $SO(10)$ subgroups, with increasing 
complexity, with symmetric and asymmetric boundary 
conditions, and with and without spacetime supersymmetry
including:
Pati--Salam \cite{ACFKR} (symmetric), \cite{NONSUSYPS}
(non--supersymmetric), \cite{PS-Class} (asymmetric); 
Flipped $SU(5)$ \cite{FRSSU5} (symmetric), \cite{FMPSU5}
(asymmetric and non--supersymmetric); Standard--like Models 
\cite{FRSSLM} (symmetric). This yielded the classification of a large number of string vacua and a multitude of three--generation models with viable phenomenological properties. All these
quasi--realistic string models are $Z_2\times Z_2$
orbifolds of six--dimensional toroidal lattices and
detailed dictionaries between the two representations
were derived \cite{AFGNM, FR1}. These free fermionic 
constructions were used to study many of the
questions pertaining to the phenomenology of the Standard Model
and beyond (for recent reviews and references see {\it e.g.}
\cite{FSPreview, FR2}). 

The possibility that an axion field 
may offer a solution to the strong CP enigma received, however, 
scarce attention in the quasi--realistic free fermionic models. 
In ref. \cite{LN1990} the question was studied in the "Revamped" flipped $SU(5)$ of ref. \cite{fsu5}, whereas in \cite{Halyo:Axions}
it was analysed in the Standard--like Model of 
ref. \cite{FARAGGI_SL_NEW}. In this paper we aim to develop a  
more systematic approach. As is well known, an
important property of the QCD axion is the existence of 
a spontaneously broken global $U(1)$ symmetry for which 
the mixed triangle diagram $SU(3)_C^2\times U(1)_{\rm axion}$ is anomalous,
where $SU(3)_C$ is the QCD gauge symmetry. A defining 
characteristic of heterotic--string theory is the existence 
of both observable and hidden non--Abelian gauge group factors. A potentially
viable axionic $U(1)$ symmetry may have anomalous diagrams with 
respect to some hidden sector non--Abelian group factors.
If the condensation scale of such a hidden non--Abelian
gauge group is too high, it invalidates the axionic 
solution to the strong CP problem. This is in fact the 
common situation that makes it difficult to realise 
the Peccei--Quinn mechanism in quasi--realistic 
heterotic--string models. Additionally, the QCD axion
potential should not receive large contributions from 
other sources that invalidate the solution to the strong
CP problem. We note that for these reasons both \cite{LN1990} and
\cite{Halyo:Axions} concluded that the Peccei--Quinn 
mechanism cannot be implemented in quasi--realistic free
fermionic models. In this paper, similar to ref. \cite{LN1990}
and \cite{Halyo:Axions}, we first identify potential global 
$U(1)$ symmetries in the free fermionic Standard--like Models. 
Our focus here is on the FNY model \cite{Faraggi:Standard_Like} and its 
variations, where "FNY" refers to the particular pairing of internal 
worldsheet fermions that is used in that model 
\cite{Faraggi:Standard_Like, IJMP1997}. 
We then perform a systematic analysis and classification 
of the hidden sector group factors in these models. 
We present three--generation models in which the hidden sector 
is broken to sufficiently small group factors, so as not to affect
the QCD axion. We note that the Standard--like Models are
particularly amenable to small hidden sector group factors because
the observable $SO(10)$ gauge symmetry is broken in these models 
by two basis vectors, whereas the flipped $SU(5)$ and Pati--Salam 
models include a single such basis vector. Modular invariance 
in the Standard--like Models then 
generically enforces that the hidden--sector is
also broken by the two basis vectors, hence producing 
smaller group factors. We then identify the conditions that
need to be satisfied for a viable QCD axion to exist in the
free fermionic models. Thus, we conclude that the jury is still out
on the question whether the Peccei--Quinn mechanism can be
realised in the free fermionic heterotic--string models. 

Our paper is organised as follows. Sections \ref{sec:strongCP} and \ref{axionsinstring} review the strong CP problem, the motivation for introducing the axion, and the emergence of axions in String Theory. This is followed in Section \ref{sec:FFF} by an introduction to the free fermionic formulation and the construction of Standard--Like Models. In this section, we systematically identify all non-enhanced hidden--sector gauge groups for Standard--Like models built from the NAHE set with three additional basis vectors. In Section \ref{FNY} we revisit the FNY model and examine the phenomenological viability of its axion candidates. Motivated by the obstacles identified in this analysis, Section \ref{sec:redHidSec} presents a model with a reduced hidden--sector gauge group of $SU(2)^4 \times U(1)^4$. Finally, we summarise the analysis in Section \ref{sec:Conc}.

\section{The Strong CP Problem}\label{sec:strongCP}
The strong Charge-Parity (CP) problem \cite{Peccei:2006} remains a significant unresolved aspect of modern particle physics and provides compelling motivation for physics beyond the Standard Model. The QCD Lagrangian admits the CP-violating topological term
\begin{equation}
\mathcal{L}_{\mathrm{QCD}}
\supset
\bar{\theta}\,\frac{g_s^2}{32\pi^2}
G_{\mu\nu}^{a}\tilde{G}^{a\mu\nu},
\end{equation}
where
\begin{equation}
\bar{\theta}
=
\theta + \arg\det M_q.
\end{equation}
Here, $\theta$ denotes the QCD vacuum angle, $M_q$ is the quark mass
matrix, and

\begin{equation}
    \widetilde{G}^{a\mu\nu}
    =
    \frac{1}{2}\epsilon^{\mu\nu\rho\sigma}
    G^a_{\rho\sigma}
\end{equation}
is the dual gluon field-strength tensor. The physically observable
parameter is therefore the combination $\bar{\theta}$ rather than the
bare vacuum angle $\theta$. Since $\bar{\theta}$ is periodic under
$\bar{\theta}\rightarrow\bar{\theta}+2\pi$, values of
$\bar{\theta}=\mathcal{O}(1)$ would generically lead to sizeable strong
CP violation.

One of the most sensitive probes of strong CP violation is the neutron
electric dipole moment. The experimental bound
\cite{Abel:2020}

\begin{equation}
    |d_n|
    <
    1.8\times10^{-26}\, e\,\mathrm{cm}
\end{equation}
implies an approximate constraint
\begin{equation}
    |\bar{\theta}|
    \lesssim
    10^{-10}.
\end{equation}
Despite this stringent constraint, the Standard Model provides no mechanism that naturally suppresses $\bar{\theta}$ to such a small value. The apparent fine-tuning of a dimensionless parameter to a
value many orders of magnitude below its natural expectation constitutes
the strong CP problem.

\subsection{Proposed Solutions to the Strong CP Problem}

Several mechanisms have been proposed to explain the smallness of the effective QCD vacuum angle. One of the earliest proposed solutions is to take the up quark to be exactly massless \cite{masslessupquark}. In this limit, a chiral rotation
of the up-quark field can be used to shift the QCD vacuum angle, rendering $\bar{\theta}$ unphysical. The strong CP phase can therefore be removed without introducing any additional symmetry or dynamical field. However, modern lattice QCD calculations determine a non-zero up-quark mass, with

\begin{equation}
    m_u(2\,\mathrm{GeV}) \simeq 2.1\,\mathrm{MeV},
\end{equation}
excluding the possibility that the up quark is exactly massless
\cite{Bazavov:2018}.

The Nelson-Barr mechanism instead assumes that CP is an exact symmetry of the fundamental theory and is broken spontaneously at a lower scale \cite{Nelson, Barr}. The theory is enlarged by additional vector-like quarks and scalar fields whose complex vacuum expectation values generate the observed CP violation in the quark sector. With an appropriate structure for the extended quark mass matrix, the effective parameter $\bar{\theta}$ can vanish at tree level despite a non-zero CKM phase. Maintaining a sufficiently small value of $\bar{\theta}$ beyond tree level places non-trivial constraints on the particle content and couplings, since radiative corrections can regenerate a strong CP phase.

Finally, the Peccei--Quinn mechanism provides a dynamical solution to the strong
CP problem by promoting the effective QCD vacuum angle to a dynamical degree of freedom \cite{CPProblem:CP}. A global anomalous
$U(1)_{\mathrm{PQ}}$ symmetry is introduced and subsequently broken spontaneously, giving rise to a pseudo-Nambu--Goldstone boson, the axion
$a(x)$. The effective strong CP phase then takes the form
\begin{equation}
    \bar{\theta}_{\mathrm{eff}}
    =
    \bar{\theta}
    +
    \frac{a(x)}{f_a},
\end{equation}
where $f_a$ denotes the axion decay constant. The addition of the PQ axion modifies the Lagrangian to contain the following kinetic and coupling terms, 
\begin{equation}
    \mathcal{L}\supset \frac{1}{2}(\partial_{\mu}a)^2+\frac{a\alpha_{s}}{f_{a}8\pi}G^{\mu\nu}\tilde{G}_{\mu\nu},
\end{equation}
where $\alpha_{s}$ is the strong fine-structure constant.  Up to the
normalisation of the Peccei--Quinn charge and QCD anomaly coefficient,
$f_a$ is set by the scale at which the $U(1)_{\mathrm{PQ}}$ symmetry is
spontaneously broken.

Non-perturbative QCD effects generate a periodic potential for the axion,
which may be written schematically as
\begin{equation}
    V(a)
    =
    \chi_{\mathrm{QCD}}
    \left[
        1-
        \cos\left(
            \bar{\theta}
            +
            \frac{a}{f_a}
        \right)
    \right],
\end{equation}
where $\chi_{\mathrm{QCD}}$ is the QCD topological susceptibility. The
minimum of this potential satisfies
\begin{equation}
    \bar{\theta}
    +
    \frac{\langle a\rangle}{f_a}
    =
    0
    \qquad
    (\mathrm{mod}\;2\pi),
\end{equation}
so that
\begin{equation}
    \bar{\theta}_{\mathrm{eff}}=0 .
\end{equation}
The strong CP phase is therefore dynamically relaxed to its
CP-conserving value. In addition to solving the strong CP problem, the
axion is also a well-motivated dark-matter candidate. 

Astrophysical, laboratory and cosmological constraints restrict the
allowed range of $f_a$. For the purposes of this work, we adopt the
same intermediate-scale axion window as in \cite{Halyo:Axions, PDG2020},
\begin{equation}
    10^{10}\,\mathrm{GeV}
    \lesssim
    f_a
    \lesssim
    10^{12}\,\mathrm{GeV},
\end{equation}
although the precise allowed interval is model-- and cosmology--dependent.

For a QCD axion, the mass is not an independent parameter, but is generated
by non-perturbative QCD effects. At leading order,

\begin{equation}
    m_a
    =
    \frac{f_\pi m_\pi}{f_a}
    \frac{\sqrt{m_u m_d}}{m_u+m_d},
\end{equation}
so that the axion mass scales inversely with the decay constant. Consequently, identifying a viable QCD axion in a string construction
requires not only an anomalous Peccei--Quinn symmetry, but also a mechanism
that breaks this symmetry at an intermediate scale rather than at the
string or Planck scale.

In the following, we focus on the Peccei--Quinn mechanism and investigate
whether an appropriate anomalous global symmetry and axion candidate arise
naturally within the free fermionic construction.

\section{Axions in String Theory}\label{axionsinstring}
Superstring theory provides a compelling extension of the Standard Model and a particularly suitable framework for incorporating axions. There are several distinct classes of axions which have been identified \cite{Halyo:Axions} in string constructions including the model--independent axion and axions arising from gauge and global symmetries specific to the model.

\subsection{Model--Independent Axion}
In heterotic string theory, the model--independent (MI) axion, $a_{1}$, arises as the pseudoscalar dual of the four-dimensional antisymmetric tensor field $B_{\mu \nu}$. Its associated three-form field strength may be written as

\begin{equation}
    H_{\mu \nu \lambda} = \frac{1}{6M} \epsilon_{\mu \nu \lambda \sigma} \partial^{\sigma} a_{1}.
\end{equation}
The field strength, $H$, is modified by gravitational and Yang-Mills Chern-Simons terms,
\begin{equation}
    H = dB \; +\; \omega_L \; -\; \omega_{YM},
\end{equation}
where $\omega_L$ and $\omega_{YM}$ denote the Lorentz and Yang--Mills Chern-Simons three-forms, respectively. The Bianchi identity gives the axion coupling,
\begin{align}
    dH &= -(Tr\,F\tilde{F} - Tr\,R\tilde{R}), \\
    \partial^{\mu}\partial_{\mu}a &= -\frac{1}{M}(Tr\,F\tilde{F} - Tr\,R\tilde{R}), 
\end{align}
from which the axion decay constant was calculated in Ref.~\cite{CHOIHARMFUL} to be,
\begin{equation}
    f_{a_{1}} \sim 10^{16} \; GeV.
\end{equation}
Assuming the cosmological energy density upper bound sets $f_{a} < 10^{12} \; GeV$, the MI axion is ruled out as a viable QCD axion candidate.

\subsection{Axions from anomalous $U(1)$s}
In addition to the model--independent axion, an axion-like degree of freedom may arise from an anomalous gauge symmetry, $U(1)_{A}$, a common feature of 
heterotic string constructions. The anomaly is cancelled by the Green-Schwarz mechanism and is accompanied by the generation of a Fayet--Iliopoulos (FI) term
\cite{DSW1987, ADS1987}. In the conventions adopted here, the FI contribution may be written as
\begin{equation}\label{eq:epsilon}
\epsilon \equiv \frac{g^2 M^2_{P}}{192 \pi^2} Tr\,Q_A , 
\end{equation}
where $g$ is the string coupling constant, $M_{P}$ is the reduced Planck mass and $Q_A$ is the anomalous $U_A$ charge.

To preserve supersymmetry near the string scale, a set of scalar fields must acquire vacuum expectation values (VEVs) such that their D-term contributions exactly cancel the contribution from $\epsilon$,
\begin{equation}\label{eq:DFlatAn}
\bigl \langle D_A \bigr \rangle= \sum_{m} Q^{(A)}_m \big|\bigl \langle \phi_m \bigr \rangle \big|^2  + \epsilon = 0 .
\end{equation}
In addition, the D-terms associated with the remaining non-anomalous Abelian gauge groups
must vanish,
\begin{equation}\label{eq:DFlat}
\bigl \langle D_i \bigr \rangle= \sum_{m} Q^{(i)}_m \big|\bigl \langle \phi_m \bigr \rangle \big|^2= 0 .
\end{equation}
These conditions determine the allowed D-flat directions of the vacuum and which of the fields must acquire VEVs.
To preserve supersymmetry, the F-flatness condition,
\begin{equation}\label{eq:FFlat}
\bigl\langle F_m \bigr\rangle
= \left\langle \frac{\partial W}{\partial \phi_m} \right\rangle
= 0,
\qquad
\bigl\langle W \bigr\rangle = 0,
\end{equation}
must also be imposed.
The axion decay constant is then determined by the VEVs and charges of all fields whose phases contribute to the axion field $a_2$,

\begin{equation}\label{eq:AxDecay}
    f^2_{a_2}= \sum_{i}Q^2_{i} \big|\bigl \langle \phi_i \bigr \rangle \big|^2 ,
\end{equation}
where the sum runs over all the fields in the flat direction. In these constructions, the FI term, $\epsilon$, is always very large, 
\begin{equation}
    |\epsilon| \sim 10^{35} GeV^2,  
\end{equation}
so that the corresponding scalar VEVs and axion decay constant are typically of order
\begin{equation}
    f_{a_2} \sim \big|\bigl \langle \phi_i \bigr \rangle \big| \sim \sqrt{\epsilon} \sim 10^{17} GeV.  
\end{equation}
This value is again too large and therefore does not constitute a viable QCD axion candidate. It is important to note that the anomalous gauge boson absorbs a linear combination of $a_1$ and $a_2$, leaving an orthogonal combination that may remain as a physical axion. The decay constant of this physical axion depends on the mixing between these fields and their anomalous couplings to QCD. While a detailed analysis of this mixing lies beyond the scope of the present discussion, the resulting decay constant will remain at a similarly high scale in the absence of additional suppression mechanisms. Consequently, mixing alone does not resolve the incompatibility with the phenomenologically preferred QCD axion range.

\subsection{Axions from Global U(1)s}\label{GlobalU(1)axion}
Free fermionic heterotic constructions also possess global
$U(1)$ symmetries associated with worldsheet currents. If such a symmetry has a non-vanishing mixed anomaly with QCD,
\begin{equation}
    Tr \, SU(3)_{C}^{2} \, U_{global}(1) \neq 0,
\end{equation}
then spontaneous breaking of the global symmetry produces a Goldstone boson with an anomalous coupling to QCD. This state may therefore play the role of a Peccei--Quinn axion.

In general, these global symmetries may also have
mixed anomalies with hidden--sector gauge groups. Consequently, hidden--sector gaugino condensation can generate an additional contribution to the axion potential, which may dominate over the QCD contribution and prevent the axion from dynamically relaxing the effective strong CP phase to a sufficiently small value. This effect was shown in \cite{Halyo:Axions}, in which axion $\mathit{{a}_{3}}$ was coupled to large hidden--sector gauge groups $SU(5)$ and $SU(3)$, resulting in a mass of 
\begin{equation}
10^{5} \, GeV < m_{a_{3}} < 10^{9} \, GeV, 
\end{equation}
which excludes this axion as a PQ axion candidate.

A further requirement is that the candidate global symmetry survive the FI-scale symmetry breaking and subsequently be broken at a lower scale, which is not generically the case. To ensure that the symmetry survives FI-scale symmetry breaking, the 't Hooft mechanism \cite{kim2017thooft} can be utilised to construct an effective global symmetry as a linear combination of the original global symmetry and a broken gauge symmetry, such that the resulting symmetry leaves the FI-scale vacuum invariant. Schematically
\begin{align}
    \phi & \rightarrow e^{i\, a(x) \,q_{gauge}} e^{i\, b \,q_{global}} \phi,  \\
    & = e^{i\, (a(x)- b )\,q_{gauge}} e^{i\, b \,(q_{global}+q_{gauge})} \phi .
\end{align}
By redefining,
\begin{align}
    \alpha(x) &= a(x)- b, \\
    \widehat{q}_{global} &= q_{global}+q_{gauge},
\end{align}
the transformation can be written as
\begin{equation}
    \phi  \rightarrow e^{i\, \alpha(x) \,q_{gauge}} e^{i\, b \,\widehat{q}_{global}} \phi,  \\
\end{equation}
where the new global symmetry is unbroken at the FI scale.

For this residual symmetry to provide a viable Peccei--Quinn symmetry, it
must subsequently be broken at an intermediate scale such that,

\begin{equation}
    10^{10}\,\mathrm{GeV}
    \lesssim
    f_{a_{3}} \sim \big|\bigl \langle \phi_g \bigr \rangle \big|
    \lesssim
    10^{12}\,\mathrm{GeV},
\end{equation}
by the vacuum expectation value of a field, $\big|\bigl \langle \phi_g \bigr \rangle \big|$, carrying non-zero charge
$\widehat q_{\mathrm{global}}$. The resulting phase then supplies the
axion degree of freedom, provided that the QCD anomaly is non-vanishing
and that competing explicit symmetry-breaking effects remain sufficiently
suppressed.

\section{Standard--Like Models in Free Fermionic Strings}\label{sec:FFF}
Standard--like models can be constructed from the four-dimensional heterotic superstring in the free fermionic formalism \cite{Faraggi:Standard_Like, FARAGGI_SL_NEW, construction, FRSSLM}.
The worldsheet conformal field theory is composed of a supersymmetric left--moving component, with spacetime bosons $X^{\mu =1,2}$ and the fermionic superpartners $\Psi^{\mu}$, and a non--supersymmetric component, characterised by the 16 complex worldsheet fermions, $\bar{\lambda}^{a=1-16}$, where these antiholomorphic, right--moving fermions are denoted with a bar. These 16 complex fermions can first be divided in half into an observable and hidden sector, with the observable sector again divided into a set of five and three fermions, 
\begin{equation}
    \bar{\lambda}^{a} \rightarrow \bar{\psi}^{1,...,5}, \bar{\eta}^{1,2,3}, \bar{\phi}^{1,...,8},
\end{equation}
where $\bar{\psi}^{1,...,5}$ generate an $SO(10)$ GUT, $\bar{\eta}^{1,2,3}$ are associated with three $U(1)$ currents, and $\bar{\phi}^{1,...,8}$ will define the hidden sector. 
Finally there are 18 real fermions in the holomorphic sector and 12 in the antiholomorphic sector, denoted by $\chi^{1,...,6}$, $y^{1,...,6}$, $\omega^{1,...,6}$ and $\bar{y}^{1,...,6}$, $\bar{\omega}^{1,...,6}$, where $\chi^{1,...,6}$ act as the superpartners of the six compact bosonic coordinate fields and the other 12 fermions cancel the remaining $c=6$ and $\bar{c}=6$ conformal anomaly.

The free fermionic formalism constructs models through assigning boundary conditions to these fermions as they propagate around non-contractible cycles on the worldsheet. To specify the boundary conditions we construct a set of basis vectors, $\{\bm{v}_i\}^n_{i=1}= \mathscr{B}$, such that components $v(f)\in (-1,1]$ denote the boundary condition of each fermion, $f$. These vectors are expressed as
    \begin{align}
\begin{split}
\bm{v} = \{
& ~v(\psi^\mu), v(\chi^{12}),v(\chi^{34}),v(\chi^{56}),v(y^1),...,v(y^6), v(w^1),...,v(w^6) \ |  \\ 
&~
v(\bar{y}^1),...,v(\bar{y}^6), v(\bar{\omega}^1),...,v(\bar{\omega}^6) ; ~v(\bar{\psi}^1),...,v(\bar{\psi}^5),~ 
v(\bar{\eta}^1),v(\bar{\eta}^2),v(\bar{\eta}^3),\\ 
&~
v(\bar{\phi}^1),...,v(\bar{\phi}^8)~\}.
\end{split}
\end{align}

Associated to these basis vectors are a set of generalised GSO phases, $C\left[\begin{smallmatrix} \bm{v}_i \\ \bm{v}_j \end{smallmatrix}\right]$, which will define a set of surviving sectors and act as coefficients of the partition function of a model.

In order to maintain the $N=1$ SCFT algebra on the holomorphic side,
we ensure the preservation of the supercurrent 
\begin{equation} \label{eq:SCurrent_Bga}
T_F(z)=i\psi^\mu \partial X^\mu(z)+i\sum_{I=1}^6 \chi^I y^I \omega^I(z),
\end{equation}
which will constrain the form of the basis vectors. Further constraints come from preserving modular invariance and can be concisely expressed as the following ABK rules \cite{ABK}:
\begin{enumerate}
     
\item \begin{equation}
    \sum_i m_i b_i = 0 \iff m_i = 0 \pmod{N_i}\quad \forall i,
\end{equation}
where $N_i$ is the smallest positive integer such that $N_i b_i = 0 $. 
\item \begin{equation}
    N_{ij}v_{i}v_{j} = 0 \pmod{4},
\end{equation}
where $N_{ij}$ is the lowest common multiple of $v_{i}$ and $v_{j}$.
\item \begin{equation}
N_{i}v_{i}v_{i} = 0 \pmod{8}.
\end{equation}
\end{enumerate}
\subsection{Standard--Like Models}
Standard--like Models are initially constructed from the NAHE set \cite{Ferrara:1987jr, Antoniadis:1987tv, NAHE2}, which produces the SO(10) observable gauge group.
\begin{align}
\begin{split}\label{eq:NAHE}
    \bm{1}&=\{\text{all}\},\\
    \bm{S}&=\{\psi^\mu,\chi^{1,...,6}\}\\
	\bm{b}_1&= \{\psi^\mu, \chi^{12}, y^{3,4,5,6} \ | \ \bar{y}^{3,4,5,6};\bar{\psi}^{1,...,5},\bar{\eta}^1\},\\
	\bm{b}_2&= \{\psi^\mu,\chi^{34},y^{1,2},w^{5,6} \ | \ \bar{y}^{1,2}, \bar{\omega}^{5,6}; \bar{\psi}^{1,...,5},\bar{\eta}^2\},\\
    \bm{b}_3&= \{\psi^\mu,\chi^{56},\omega^{1,2,3,4} \ | \ \bar{\omega}^{1,2,3,4} ; \bar{\psi}^{1,...,5},\bar{\eta}^3\}. 
\end{split}
\end{align}
This defines the orbifold
\begin{equation}
    \frac{T^2 \times T^2 \times T^2}{\mathbb{Z}_2 \times \mathbb{Z}_2},
\end{equation}
where the six compactified dimensions are decomposed into three complex two-tori. The vectors $\{\bm{1}, \bm{S}\}$ represent an $\mathcal{N}=4$ spacetime supersymmetry, which is reduced to $\mathcal{N}=1$ through the addition of the two independent orbifold twists. The three twisted sectors, $\bm{b}_1$, $\bm{b}_2$ and $\bm{b}_3$, each leave one complex plane invariant while twisting the remaining two. Each of these vectors contributes 16 copies of a $\bm{16}/\overline{\bm{16}}$ of SO(10).  The combination 
\begin{equation}
\bm{\zeta} = \bm{1}+\bm{b}_{1}+\bm{b}_{2}+\bm{b}_{3} = \{\bar{\phi}^{1,...,8}\},
\end{equation}
gives rise to the vector bosons that 
enhance the SO(16) hidden sector gauge symmetry to $E_8$. 

Breaking this $SO(10)$ gauge group down to the Standard Model gauge group is done in two steps. The first is to break the $SO(10) \rightarrow SO(6) \times SO(4)$ through a Pati--Salam vector, $\bm{\alpha}$, with the general form 
\begin{equation}
    \bm{\alpha} = \bm{A} + \{\bar{\psi}^{123}\} + \bm{B},
\end{equation}
where without loss of generality we can assume $\{\psi^{\mu}, \chi^{1,...,6}=0\}$, and so $\bm{A}$ describes the boundary conditions of the worldsheet fermions,
\begin{align}\label{eq:A_vec}
    \bm{A}= \{A(y^{1,...,6},w^{1,...,6}) \ | \ A(\bar{y}^{1,...,6},\bar{w}^{1,...,6}); A(\bar{\eta}^1),A(\bar{\eta}^2),A(\bar{\eta}^3)\}  , 
\end{align}
and $\bm{B}$ will assign boundary conditions to the hidden sector fermions. Pati-Salam vectors of this type were classified in \cite{PS-Class}, and we adopt a similar notation here, by defining six partial vectors:
\begin{equation}
\begin{aligned}
\bm{A}_L^{(1)} &\equiv \{A(y^{3,4,5,6})\}, 
&\qquad \bm{A}_R^{(1)} &\equiv \{A(\bar{y}^{3,4,5,6})\},\\
\bm{A}_L^{(2)} &\equiv \{A(y^{1,2},\omega^{5,6})\}, 
&\qquad \bm{A}_R^{(2)} &\equiv \{A(\bar{y}^{1,2},\bar{\omega}^{5,6})\},\\
\bm{A}_L^{(3)} &\equiv \{A(\omega^{1,2,3,4})\}, 
&\qquad \bm{A}_R^{(3)} &\equiv \{A(\bar{\omega}^{1,2,3,4})\}.
\end{aligned}
\end{equation}
From these we can define, 
\begin{equation}
\begin{aligned}
\delta_L^i &\equiv \left\|\bm{A}_L^{(i)}\right\|,
&\qquad
\delta_R^i &\equiv \left\|\bm{A}_R^{(i)}\right\|,
\end{aligned}
\end{equation}
to express the difference between the internal periodic fermions that $\bm{\alpha}$ shares with the $\bm{b}_{1,2,3}$ basis vectors:
\begin{equation}
    \delta^i \equiv \delta_L^i-\delta_R^i, \text{   } i=1,2,3.
\end{equation}

Additionally, to simplify notation we also define
\begin{equation}
(k_1,k_2,k_3)\equiv(A(\bar{\eta}^1),A(\bar{\eta}^2),A(\bar{\eta}^3)).
\end{equation}
It is this vector that is responsible for Doublet-Triplet Splitting \cite{Faraggi1994b, Faraggi2001a}, where
\begin{equation}
    \begin{cases}
    k_j=1 \ \ \  \ \text{Higgs Triplets retained}\\
    k_j=0 \ \ \  \ \text{Higgs Doublets retained}
\end{cases}
\end{equation}
Therefore, for $\bm{\alpha}$ to project all the harmful triplets from the model, we would require: 
\begin{equation}
(k_1,k_2,k_3)\equiv(0,0,0).
\end{equation}
We will also define
\begin{equation}
    K = k_1 +k_2+k_3, 
\end{equation}
which will be useful when considering which hidden sector gauge groups can be created.
Finally to preserve modular invariance, we will assume that $N_{\bm{\alpha}}=2$ and therefore require 
\begin{align}
\bm{\alpha} \cdot \bm{b}_1 &\ \implies\ \delta^1 - 2k_1= 2 \ \text{mod}\ 4 , \label{eq:MI_Ab1}\\
\bm{\alpha} \cdot \bm{b}_2 &\ \implies\ \delta^2 -2k_2 = 2 \ \text{mod}\ 4 , \label{eq:MI_Ab2}\\
\bm{\alpha} \cdot \bm{b}_3 &\ \implies\ \delta^3 -2k_3 = 2 \ \text{mod}\ 4 , \label{eq:MI_Ab3}\\ 
\bm{\alpha} \cdot\bm{\alpha} &\ \implies\ \delta^1+\delta^2+\delta^3 -2K- 2\bm{B} \cdot \bm{B}= 2 \ \text{mod}\ 8. \label{eq:MI_AA}
\end{align}

Assigning complex boundary conditions to the hidden sector would loosen these constraints by increasing $N_{\bm{\alpha}}$ from $2$ to $4$.

The second step is to break from the Pati--Salam gauge group to the 
Standard Model gauge group. This is done through the addition of a vector, $\bm{\gamma}$, which must take the general form
\begin{equation}
    \bm{\gamma} = \bm{C} + \{(\bar{\psi}^{12345},\bar{\eta}^{123}) = \frac{1}{2}\} + \bm{D},
\end{equation}
where we can again assume $\{\psi^{\mu}, \chi^{1,...,6}=0\}$, and $\bm{C}$ assigns real boundary conditions to the fermions
\begin{align}\label{eq:C_vec}
    \bm{C}= \{C(y^{1,...,6},w^{1,...,6}) \ | \ C(\bar{y}^{1,...,6},\bar{w}^{1,...,6})\}  , 
\end{align}
and $\bm{D}$ assigns integer or half boundary conditions to the hidden sector. This vector breaks the observable $SO(6) \times SO(4) \rightarrow SU(3)_C \times U(1)_C \times SU(2)_L \times U(1)_L$ through the assignment of $ \frac{1}{2}$ boundary conditions to $\bar{\psi}^{12345}$.

We define
\begin{equation}
\begin{aligned}
\bm{C}_L^{(1)} &\equiv \{C(y^{3,4,5,6})\}, 
&\qquad \bm{C}_R^{(1)} &\equiv \{C(\bar{y}^{3,4,5,6})\},\\
\bm{C}_L^{(2)} &\equiv \{C(y^{1,2},\omega^{5,6})\}, 
&\qquad \bm{C}_R^{(2)} &\equiv \{C(\bar{y}^{1,2},\bar{\omega}^{5,6})\},\\
\bm{C}_L^{(3)} &\equiv \{C(\omega^{1,2,3,4})\}, 
&\qquad \bm{C}_R^{(3)} &\equiv \{C(\bar{\omega}^{1,2,3,4})\}.
\end{aligned}
\end{equation}
\begin{equation}
\begin{aligned}
\Delta_L^i &\equiv \left\|\bm{C}_L^{(i)}\right\|,
&\qquad
\Delta_R^i &\equiv \left\|\bm{C}_R^{(i)}\right\|,
\end{aligned}
\end{equation}
such that
\begin{equation}
    \Delta^i \equiv \Delta_L^i-\Delta_R^i, \text{   } i = 1,2,3.
\end{equation}
From this we can express the modular invariance constraints on $\bm{\gamma}$:
\begin{align}
\bm{\gamma} \cdot \bm{b}_1 &\ \implies\ \Delta^1 = 0 \ \text{mod}\ 2 , \label{eq:MI_Gb1}\\
\bm{\gamma} \cdot \bm{b}_2 &\ \implies\ \Delta^2 = 0 \ \text{mod}\ 2 , \label{eq:MI_Gb2}\\
\bm{\gamma} \cdot \bm{b}_3 &\ \implies\ \Delta^3 = 0 \ \text{mod}\ 2 , \label{eq:MI_Gb3}\\ 
\bm{\gamma} \cdot \bm{\alpha} &\ \implies\ \bm{A} \cdot \bm{C} -\frac{1}{2}K - 2 \bm{B} \cdot \bm{D} = 1 \ \text{mod}\ 2 , \label{eq:MI_Gb4}\\ 
\bm{\gamma} \cdot\bm{\gamma} &\ \implies\ \Delta^1+\Delta^2+\Delta^3 - 2\bm{D} \cdot \bm{D}= 0 \ \text{mod}\ 4. \label{eq:MI_GG}
\end{align}
The equations above show that there is a lot more freedom in how $\bm{\gamma}$ is constructed compared to $\bm{\alpha}$, which comes from $N_{\bm{\gamma}}=4$. 

Finally, to reduce the degeneracy of the fermionic generations to one, we will require one more additional vector, $\bm{\beta}$. The main constraints on this vector are in the internal fermions. For completeness, we can define
\begin{equation}
\begin{aligned}
\bm{E}_L^{(1)} &\equiv \{\beta(y^{3,4,5,6})\}, 
&\qquad \bm{E}_R^{(1)} &\equiv \{\beta(\bar{y}^{3,4,5,6})\},\\
\bm{E}_L^{(2)} &\equiv \{\beta(y^{1,2},\omega^{5,6})\}, 
&\qquad \bm{E}_R^{(2)} &\equiv \{\beta(\bar{y}^{1,2},\bar{\omega}^{5,6})\},\\
\bm{E}_L^{(3)} &\equiv \{\beta(\omega^{1,2,3,4})\}, 
&\qquad \bm{E}_R^{(3)} &\equiv \{\beta(\bar{\omega}^{1,2,3,4})\}.
\end{aligned}
\end{equation}
To ensure the fermionic generations have a degeneracy of one, we must ensure linear independence of the vectors across the three sectors,
\begin{equation}
     x\bm{A}^{i}+y\bm{C}^{i}+z\bm{E}^{i}=0
\quad\Longrightarrow\quad
x=y=z=0,
\end{equation}
where $\bm{A}^{i} =\{\bm{A}_{L}^{i}, \bm{A}_{R}^{i}\} $, $\bm{C}^{i} =\{\bm{C}_{L}^{i}, \bm{C}_{R}^{i}\} $, $\bm{E}^{i} =\{\bm{E}_{L}^{i}, \bm{E}_{R}^{i}\} $, and $i =1,2,3$. 

\subsection{The Hidden Sector}
Given that the axion couples to the hidden sector gauge group, it is worth exploring which hidden sector gauge groups are achievable. This relies on the values of $(k_1, k_2, k_3)$.
We begin with the assumption that the Pati--Salam vector, $\bm{\alpha}$ is constructed with only real boundary conditions. Equations (\ref{eq:MI_Ab1}-\ref{eq:MI_AA}) impose that the vector $\bm{B}$ can only take 3 forms,
\begin{align}
    \bm{B}_0 &= \{0\}, \\
    \bm{B}_2 &= \{\bar{\phi}^{1,2}\}, \\
    \bm{B}_4 &= \{\bar{\phi}^{1,2,3,4}\},
\end{align}
with $\bm{B}_0$ ruled out by (\ref{eq:MI_Gb4}) in the case that $K$ is even. In this case, the hidden sector gauge group must be broken down to $SO(4) \times SO(12)$ or $SO(8) \times SO(8)$.

Equations (\ref{eq:MI_Gb1}-\ref{eq:MI_GG}) require the hidden sector of vector $\bm{\gamma}$ to assign $\frac{1}{2}$ boundary conditions to four hidden fermions, with one or three of these overlapping with $\bm{\alpha}$ for $K = 0,2$ and zero, two or four overlapping with $\bm{\alpha}$ when $K = 1,3$.  Tables \ref{tab:hidden-gauge-groupsk0} and \ref{tab:hidden-gauge-groupsk1} show that this confines the form of the hidden sector gauge group to be $SU(3) \times SO(4)\times U(1)^{4} $ or $SU(3) \times SO(6) \times U(1)^3$ for $K = 0,2$, and to just 10 unique gauge groups for $K = 1,3$, assuming that the gauge group is not enhanced by the $\bm{\zeta}$ vector, for example.

\begin{table}[ht]
\centering
\begin{tabular}{|c|c|c|}
\hline
 & $\bm{D}$ & Group \\ 
\hline

\multirow{4}{*}{$\bm{B}_2$}
& $\{\bar{\phi}^{1,3,4,5}=\frac{1}{2}, \bar{\phi}^{2}=0/1\}$
& $ SU(3) \times SO(6) \times U(1)^3 $ \\ 
\cline{2-3}

& $\{\bar{\phi}^{1,3,4,5}=\frac{1}{2},\bar{\phi}^{2}=0/1, \bar{\phi}^{6}\}$
& $SU(3) \times SO(4)\times U(1)^{4} $ \\ 
\cline{2-3}
& $\{\bar{\phi}^{1,3,4,5}=\frac{1}{2},\bar{\phi}^{2}=0/1, \bar{\phi}^{6,7}\}$
& $SU(3) \times SO(4)\times U(1)^{4} $ \\ 
\cline{2-3}
& $\{\bar{\phi}^{1,3,4,5}=\frac{1}{2},\bar{\phi}^{2}=0/1, \bar{\phi}^{6,7,8}\}$
&  $SU(3) \times SO(6) \times U(1)^3  $ \\ 
\hline
\multirow{4}{*}{$\bm{B}_4$}
& $\{\bar{\phi}^{1,5, 6,7}=\frac{1}{2}, \bar{\phi}^{8}=0/1\}$
& $ SU(3) \times SO(6) \times U(1)^3 $ \\ 
\cline{2-3}
& $\{\bar{\phi}^{1,5, 6,7}=\frac{1}{2}, \bar{\phi}^{8}=0/1,\bar{\phi}^{2} \}$
& $SU(3) \times SO(4)\times U(1)^{4} $ \\ 
\cline{2-3}
& $\{\bar{\phi}^{1,5, 6,7}=\frac{1}{2}, \bar{\phi}^{8}=0/1,\bar{\phi}^{2,3} \}$
& $SU(3) \times SO(4)\times U(1)^{4} $ \\ 
\cline{2-3}
& $\{\bar{\phi}^{1,5, 6,7}=\frac{1}{2}, \bar{\phi}^{8}=0/1,\bar{\phi}^{2,3,4} \}$
& $SU(3) \times SO(6)\times U(1)^{3} $ \\ 
\cline{2-3}
& $\{\bar{\phi}^{1,2,3,5}=\frac{1}{2}, \bar{\phi}^{4}=0/1 \}$
& $SU(3) \times SO(6)\times U(1)^{3} $ \\ 
\cline{2-3}
& $\{\bar{\phi}^{1,2,3,5}=\frac{1}{2}, \bar{\phi}^{4}=0/1,\bar{\phi}^{6} \}$
& $SU(3) \times SO(4)\times U(1)^{4} $ \\ 
\cline{2-3}
& $\{\bar{\phi}^{1,2,3,5}=\frac{1}{2}, \bar{\phi}^{4}=0/1,\bar{\phi}^{6,7} \}$
& $SU(3) \times SO(4)\times U(1)^{4} $ \\ 
\cline{2-3}
& $\{\bar{\phi}^{1,2,3,5}=\frac{1}{2}, \bar{\phi}^{4}=0/1,\bar{\phi}^{6,7,8} \}$
& $SU(3) \times SO(6)\times U(1)^{3} $ \\ 
\hline
\end{tabular}
\caption{Resultant non-enhanced hidden-sector gauge groups when $\bm{\alpha}$ and $\bm{\gamma}$ are added to the NAHE set, assuming $K = 0$ mod 2.}
\label{tab:hidden-gauge-groupsk0}
\end{table}

\begin{table}[ht]
\centering
\begin{tabular}{|c|c|c|}
\hline
 & $\bm{D}$ & Group \\ 
\hline
\multirow{4}{*}{$\bm{B}_0$}
& $\{\bar{\phi}^{1,2,3,4}=\frac{1}{2}\}$ (A)
& $ SU(4) \times SO(8) \times U(1) $ \\ 
\cline{2-3}
& $\{\bar{\phi}^{1,2,3,4}=\frac{1}{2}, \bar{\phi}^{5}\}$ (B)
& $SU(4) \times SO(6)\times U(1)^{2} $ \\ 
\cline{2-3}
& $\{\bar{\phi}^{1,2,3,4}=\frac{1}{2}, \bar{\phi}^{5,6}\}$
& $SU(4) \times SO(4)^2\times U(1) $ \\ 
\cline{2-3}
& $\{\bar{\phi}^{1,2,3,4}=\frac{1}{2}, \bar{\phi}^{5,6,7}\}$
& $SU(4) \times SO(6)\times U(1)^{2} $ \\ 
\cline{2-3}
& $\{\bar{\phi}^{1,2,3,4}=\frac{1}{2}, \bar{\phi}^{5,6,7,8}\}$
&  $SU(4) \times SO(8) \times U(1)  $ \\ 
\hline
\multirow{6}{*}{$\bm{B}_2$}
& $\{\bar{\phi}^{3,4,5,6}=\frac{1}{2}\}$ 
& $ SU(4) \times SO(4)^2 \times U(1) $ \\ 
\cline{2-3}

& $\{\bar{\phi}^{3,4,5,6}=\frac{1}{2}, \bar{\phi}^{1}\}$ (C)
& $ SU(4) \times SO(4) \times U(1)^3 $ \\ 
\cline{2-3}
& $\{\bar{\phi}^{3,4,5,6}=\frac{1}{2}, \bar{\phi}^{1,2} \,\text{or}\, \bar{\phi}^{7,8}\}$
& $ SU(4) \times SO(4)^2 \times U(1) $ \\ 
\cline{2-3}

& $\{\bar{\phi}^{3,4,5,6}=\frac{1}{2},\bar{\phi}^{1,7}=1\}$
&  $SU(4)  \times U(1)^5  $ \\ 
\cline{2-3}
& $\{\bar{\phi}^{1,2,3,4}=\frac{1}{2}\}$ (D)
&  $SU(2)^2 \times SO(8)  \times U(1)^2  $ \\ 
\cline{2-3}
& $\{\bar{\phi}^{1,2,3,4}=\frac{1}{2}, \bar{\phi}^{5}=1 \} (E)$
&  $SU(2)^2 \times SO(6)  \times U(1)^3  $ \\ 
\cline{2-3}
& $\{\bar{\phi}^{1,2,3,4}=\frac{1}{2}, \bar{\phi}^{5,6}=1 \}$
&  $SU(2)^2 \times SO(4)^2  \times U(1)^2  $ \\ 
\cline{2-3}
\hline
\multirow{9}{*}{$\bm{B}_4$}
& $\{\bar{\phi}^{5,6,7,8}=\frac{1}{2}\}$
& $ SU(4) \times SO(8) \times U(1) $ \\ 
\cline{2-3}
& $\{\bar{\phi}^{5,6,7,8}=\frac{1}{2}, \bar{\phi}^{1} \}$
& $ SU(4) \times SO(6) \times U(1)^2 $ \\ 
\cline{2-3}
& $\{\bar{\phi}^{5,6,7,8}=\frac{1}{2}, \bar{\phi}^{1,2} \}$
& $ SU(4) \times SO(4)^2 \times U(1) $ \\ 
\cline{2-3}
& $\{\bar{\phi}^{5,6,7,8}=\frac{1}{2}, \bar{\phi}^{1,2,3} \}$
& $ SU(4) \times SO(6) \times U(1)^2 $ \\ 
\cline{2-3}
& $\{\bar{\phi}^{5,6,7,8}=\frac{1}{2}, \bar{\phi}^{1,2,3,4} \}$
& $ SU(4) \times SO(8) \times U(1) $ \\ 
\cline{2-3}
& $\{\bar{\phi}^{1,2,5,6}=\frac{1}{2} \}$
& $ SU(2)^2 \times SO(4)^2 \times U(1)^2 $ \\ 
\cline{2-3}
& $\{\bar{\phi}^{1,2,5,6}=\frac{1}{2},\bar{\phi}^{3} \} (F) $
& $ SU(2)^2 \times SO(4) \times U(1)^4 $ \\ 
\cline{2-3}
& $\{\bar{\phi}^{1,2,5,6}=\frac{1}{2},\bar{\phi}^{3,4} \,\text{or}\,\bar{\phi}^{7,8} \}$
& $ SU(2)^2 \times SO(4)^2 \times U(1)^2 $ \\ 
\cline{2-3}
& $\{\bar{\phi}^{1,2,5,6}=\frac{1}{2},\bar{\phi}^{3,7} \}$
& $ SU(2)^2 \times U(1)^6 $ \\ 
\cline{2-3}
& $\{\bar{\phi}^{1,2,5,6}=\frac{1}{2},\bar{\phi}^{3,4,7} \}$
& $ SU(2)^2 \times SO(4) \times U(1)^4 $ \\ 
\cline{2-3}
& $\{\bar{\phi}^{1,2,3,4}=\frac{1}{2} \}$
& $ SU(4) \times SO(8) \times U(1) $ \\ 
\cline{2-3}
& $\{\bar{\phi}^{1,2,3,4}=\frac{1}{2},\bar{\phi}^{5} \}$
& $ SU(4) \times SO(6) \times U(1)^2 $ \\ 
\cline{2-3}
& $\{\bar{\phi}^{1,2,3,4}=\frac{1}{2},\bar{\phi}^{5,6} \}$
& $ SU(4) \times SO(4)^2 \times U(1) $ \\ 
\cline{2-3}
& $\{\bar{\phi}^{1,2,3,4}=\frac{1}{2},\bar{\phi}^{5,6,7} \}$
& $ SU(4) \times SO(6) \times U(1)^2 $ \\ 
\cline{2-3}
& $\{\bar{\phi}^{1,2,3,4}=\frac{1}{2},\bar{\phi}^{5,6,7,8} \}$
& $ SU(4) \times SO(8) \times U(1) $ \\ 

\hline
\end{tabular}
\caption{Resultant non-enhanced hidden--sector gauge groups when $\bm{\alpha}$ and $\bm{\gamma}$ are added to the NAHE set, assuming $K = 1$ mod 2. Labels (A-F) are used as example models in Table \ref{tab:hidden-gauge-groups-extendedk1}.}
\label{tab:hidden-gauge-groupsk1}
\end{table}

Finally, we must consider vector $\bm{\beta}$. Assuming only real boundary conditions, the hidden sector of $\bm{\beta}$ must take a similar form to $\bm{\alpha}$, with an even number of periodic fermions. There is only a limited effect this can have on the hidden sector. Beginning with $K=0,2$: 
\begin{align}\label{eq:HidPos}
\begin{split}
    SU(3) \times SO(6)\times U(1)^{3} & \rightarrow SU(3) \times SO(4)\times U(1)^{4} \\
    & \rightarrow SU(2) \times SO(6)\times U(1)^{4} \\
    & \rightarrow SU(2) \times SO(4)\times U(1)^{5} \\
    SU(3) \times SO(4)\times U(1)^{4} & \rightarrow SU(2) \times SO(4) \times U(1)^{5} \\
    & \rightarrow SU(3) \times U(1)^{6} \\
    & \rightarrow SU(2) \times U(1)^{7}
    \end{split}
\end{align}
Thus the six unique hidden sector gauge groups listed in (\ref{eq:HidPos}) are exhaustive prior to enhancement. Specifically, this is the case for Standard--like phenomenological models which project the three untwisted Higgs triplets and retain the untwisted Higgs doublets. Now considering the case with $K=1,3$, for brevity we simply list the allowed gauge groups in Table \ref{tab:hidden-gauge-groups-extendedk1}, with an example of how they are achieved.

\begin{table}[ht]
\centering
\small
\renewcommand{\arraystretch}{1.25}
\begin{tabular}{|c|c|c|}
\hline
Initial Gauge Group & Breaking Vector
& Resulting Gauge Group \\ \hline

$SU(2)^2\times SO(4)\times U(1)^4\;(F)$
& $\{\bar\phi^{1,3,5,7}\}$
& $U(1)^8$ \\ \hline

$SU(2)^2\times SO(4)\times U(1)^4\;(F)$
& $\{\bar\phi^{1,7}\}$
& $SU(2)\times U(1)^7$ \\ \hline

$SU(2)^2\times SO(4)\times U(1)^4\;(F)$
& $\{\bar\phi^{3,7}\}$
& $SU(2)^2\times U(1)^6$ \\ \hline

$SU(2)^2\times SO(4)\times U(1)^4\;(F)$
& $\{\bar\phi^{1,5}\}$
& $SO(4)\times U(1)^6$ \\ \hline

$SU(4)\times SO(4)\times U(1)^3\;(C)$
& $\{\bar\phi^{3,7}\}$
& $SU(3)\times U(1)^6$ \\ \hline

$SU(2)^2\times SO(6)\times U(1)^3\;(E)$
& $\{\bar\phi^{1,6}\}$
& $SU(2)\times SO(4)\times U(1)^5$ \\ \hline

$SU(4)\times SO(4)\times U(1)^3\;(C)$
& $\{\bar\phi^{3,4}\}$
& $SU(2)^2\times SO(4)\times U(1)^4$ \\ \hline

$SU(2)^2\times SO(8)\times U(1)^2\;(D)$
& $\{\bar\phi^{1,3,5,6}\}$
& $SO(4)^2\times U(1)^4$ \\ \hline

$SU(4)\times SO(6)\times U(1)^2\;(B)$
& $\{\bar\phi^{1,6}\}$
& $SU(3)\times SO(4)\times U(1)^4$ \\ \hline

$SU(4)\times SO(4)\times U(1)^3\;(C)$
& $\{\bar\phi^{1,7}\}$
& $SU(4)\times U(1)^5$ \\ \hline

$SU(2)^2\times SO(6)\times U(1)^3\;(E)$
& $\{\bar\phi^{1,3}\}$
& $SO(6)\times U(1)^5$ \\ \hline

$SU(2)^2\times SO(8)\times U(1)^2\;(D)$
& $\{\bar\phi^{5,6}\}$
& $SU(2)^2\times SO(4)^2\times U(1)^2$ \\ \hline

$SU(2)^2\times SO(8)\times U(1)^2\;(D)$
& $\{\bar\phi^{1,5}\}$
& $SU(2)\times SO(6)\times U(1)^4$ \\ \hline

$SU(4)\times SO(6)\times U(1)^2\;(B)$
& $\{\bar\phi^{5,6}\}$
& $SU(4)\times SO(4)\times U(1)^3$ \\ \hline

$SU(4)\times SO(6)\times U(1)^2\;(B)$
& $\{\bar\phi^{1,2}\}$
& $SU(2)^2\times SO(6)\times U(1)^3$ \\ \hline

$SU(4)\times SO(8)\times U(1)\;(A)$
& $\{\bar\phi^{1,5}\}$
& $SU(3)\times SO(6)\times U(1)^3$ \\ \hline

$SU(4)\times SO(8)\times U(1)\;(A)$
& $\{\bar\phi^{5,6}\}$
& $SU(4)\times SO(4)^2\times U(1)$ \\ \hline

$SU(2)^2\times SO(8)\times U(1)^2\;(D)$
& $\{\bar\phi^{1,3}\}$
& $SO(8)\times U(1)^4$ \\ \hline

$SU(4)\times SO(6)\times U(1)^2\;(B)$
& $\{\bar\phi^{1,2,3,4}\}$
& $SU(4)\times SO(6)\times U(1)^2$ \\ \hline

$SU(4)\times SO(8)\times U(1)\;(A)$
& $\{\bar\phi^{1,2}\}$
& $SU(2)^2\times SO(8)\times U(1)^2$ \\ \hline

$SU(4)\times SO(8)\times U(1)\;(A)$
& $\{\bar\phi^{1,2,3,4}\}$
& $SU(4)\times SO(8)\times U(1)$ \\ \hline

\end{tabular}
\caption{Possible NS-sector hidden gauge groups for
$K=1,3$ Standard--like Models. The labels $A$-$F$ specify the
initial hidden boundary conditions with only $\bm{\alpha}$ and $\bm{\gamma}$ added to the NAHE set, described in Table \ref{tab:hidden-gauge-groupsk1}. Gauge enhancements from other sectors are excluded.}
\label{tab:hidden-gauge-groups-extendedk1}
\end{table}

For the greatest chance of producing an axion of viable mass, models with small gauge groups should be prioritised. Enhancements to the gauge group should therefore be avoided where possible. One way enhancements can be avoided is to build the $\bm{\gamma}$ vector with real boundary conditions in the hidden sector, such that 
\begin{equation}
    \bm{x} = 2\bm{\gamma} = \{\bar{\psi}^{1,...,5}, \bar{\eta}^{1,2,3}\}
\end{equation}
is present in the spectrum, and may act as a projector to hidden sector enhancements. By Eq.~\ref{eq:MI_Gb4}, this forces $\bm{\alpha}$ to contain imaginary boundary conditions in the hidden sector, and will reduce constraints (\ref{eq:MI_Ab1}-\ref{eq:MI_AA}) to

\begin{align}
\bm{\alpha} \cdot \bm{b}_1 &\ \implies\ \delta^1 -2k_1 = 0 \ \text{mod}\ 2 , \label{eq:MI_Ab12}\\
\bm{\alpha} \cdot \bm{b}_2 &\ \implies\ \delta^2 -2k_2= 0 \ \text{mod}\ 2 , \label{eq:MI_Ab22}\\
\bm{\alpha} \cdot \bm{b}_3 &\ \implies\ \delta^3 -2k_3= 0 \ \text{mod}\ 2 , \label{eq:MI_Ab32}\\ 
\bm{\alpha} \cdot\bm{\alpha} &\ \implies\ \delta^1+\delta^2+\delta^3 -2K - 2\bm{B} \cdot \bm{B}= 0 \ \text{mod}\ 4. \label{eq:MI_AA2}
\end{align}
This also has the advantage of adding vectorial sectors $\bm{b}_i +\bm{x}$ to the model, which can be utilised in top-quark mass coupling \cite{cfr}, for example. However, this introduces the vector 
\begin{equation}
    \bm{z}_1 = 2\bm{\alpha} = \{\bar{\phi}^{1,2,3,4}\},
\end{equation}
which in turn may add additional enhancements that must be accounted for.

\section{Axions in FNY Model}\label{FNY}
The FNY Model \cite{Faraggi:Standard_Like} (developed in the early 1990s) is an example of a three-generation, $\mathcal{N}=1$ supersymmetric heterotic string model, built from the NAHE set and supplemented by three vectors $\{b_4,\alpha,\beta\}$,

\begin{align}
\begin{split}
 1=&\left\{\psi^{1,2}, \chi^{1, \ldots 6} y^{1, \ldots 6}, w^{1, .6} \mid \bar{y}^{3, .6}, \bar{w}^{1, .6}, \bar{\psi}^{1, \ldots 5}, \bar{\eta}^{1,2,3}, \bar{\phi}^{1, .8}\right\} \\
 S=&\left\{\psi^{1,2}, \chi^{1, \ldots 6}\right\} \\
 b_{1}=&\left\{\psi^{1,2}, \chi^{1,2}, y^{3 \ldots 6} \mid \bar{y}^{3 \ldots 6}, \bar{\psi}^{1\ldots 5}, \bar{\eta}^{1}\right\} \\
 b_{2}=&\left\{\psi^{1,2}, \chi^{3,4}, y^{1}\omega^{6},{y}^{2}\bar{y}^{2}, \omega^{5}\bar\omega^{5},\bar y^{1}\bar \omega^{6}  \mid \bar{\psi}^{1, \ldots 5}, \bar{\eta}^{2}\right\} \\
 b_{3}=&\left\{\psi^{1,2}, \chi^{5,6}, \omega^{1}\omega^{3}, \omega^{2} \bar\omega^{2}, \bar\omega^{1}\bar\omega^{3}, \omega^{4}\bar\omega^{4} \mid \bar{\psi}^{1, . .5}, \bar{\eta}^{3}\right\}\\
 b_{4}=&\left\{\psi^{1,2}, \chi^{1,2}, y^{3,6}, \bar y^{3,6}, \omega^{4}\bar\omega^{4}, \omega^{5}\bar \omega^{5}, \mid \bar{\psi}^{1, . .5}, \bar{\eta}^{1}\right\}\\
 \alpha= &\left\{\psi^{1,2}, \chi^{5,6},\omega^{1}\omega^{3}, \bar{y}^{3} \bar{y}^{6},\bar y^{1}\bar \omega^{6}, \omega^{4} \bar\omega^{4},{y}^{2}\bar{y}^{2} \mid \bar{\psi}^{1, \ldots, 3},\bar{\eta}^{1,2}, \bar{\phi}^{1, \ldots, 4}  \right\} \\
 \beta= &\{\psi^{1,2}, \chi^{3,4},y^{1} \omega^{6}, y^{5} \bar{y}^{5}, \omega^{2} \bar\omega^{2}, \bar y^{1}\bar \omega^{6}, \bar{y}^{3} \bar{y}^{6} \mid \\ 
&\frac{1}{2}\left(\bar{\psi}^{1, \ldots, 5},\bar{\eta}^{1,2,3}\right), \bar{\phi}^{3,4},\frac{1}{2}\left(\bar{\phi}^{1}, \bar{\phi}^{5,6,7}\right)  \} 
\end{split}
\end{align}

The basis vectors $\bf{\alpha}$ and $\bf{\beta}$ break the gauge group to 
\begin{equation}
    \underbrace{SU(3)_C\times SU(2)_L\times U(1)_C\times U(1)_L}
    _{\text{observable } SO(10)\text{ subgroup}}
    \times U(1)_{1\ldots6}
    \times \underbrace{SU(3)_H\times SO(4)_H\times U(1)^{4}}_{\text{hidden}},
\end{equation}
with the potential hidden--sector enhancements projected by $\bm{b}_4$. The six right--moving $U(1)_{1,...,6}$ currents are associated with worldsheet fermions $\bar{\eta}^1$, $\bar{\eta}^2$, $\bar{\eta}^3$, $\bar{y}^3\bar{y}^6$, $\bar{y}^1\bar{\omega}^6$ and $\bar{\omega}^1\bar{\omega}^3$. To completely define the model, we give the GGSO phase matrix and trilinear superpotential, taken directly from \cite{Faraggi:Standard_Like}. The complete spectrum is also included in Appendix \ref{FNYSPECTRUM}.

\begin{equation}\label{FNYGGSO}
\resizebox{0.90\textwidth}{!}{$\displaystyle
C\left[
\begin{matrix}
\bm{v}_i\\
\bm{v}_j
\end{matrix}
\right]
=
\bordermatrix{
& \mathds{1} & \mathbf{S} & \mathbf{b}_1 & \mathbf{b}_2
& \mathbf{b}_3 & \mathbf{b}_4 & \bm{\alpha} & \bm{\beta} \cr
\mathds{1}
& (-1,0) & (~~1,0) & (-1,0) & (-1,0) & (-1,0) & (1,0) & (-1,0) & (~~0,1) \cr
\mathbf{S}
& (~~1,0) & (~~1,0) & (~~1,0) & (~~1,0)
& (~~1,0) & (~~1,0) & (~~1,0) & (~~1,0) \cr
\mathbf{b}_1
& (-1,0) & (-1,0) & (-1,0) & (-1,0)
& (-1,0) & (-1,0) & (-1,0) & (~~0,1) \cr
\mathbf{b}_2
& (-1,0) & (-1,0) & (-1,0) & (-1,0)
& (-1,0) & (-1,0) & (-1,0) & (~~0,1) \cr
\mathbf{b}_3
& (-1,0) & (-1,0) & (-1,0) & (-1,0)
& (-1,0) & (-1,0) & (-1,0) & (-1,0) \cr
\mathbf{b}_4
& (~~1,0) & (-1,0) & (-1,0) & (-1,0)
& (-1,0) & (~~1,0) & (-1,0) & (~~0,1) \cr
\bm{\alpha}
& (-1,0) & (-1,0) & (-1,0) & (-1,0)
& (-1,0) & (-1,0) & (~~1,0) & (~~1,0) \cr
\bm{\beta}
& (~~1,0) & (-1,0) & (~~1,0) & (-1,0)
& (~~1,0) & (~~1,0) & (-1,0) & (~~1,0) \cr
}
$},
\end{equation}
where $(a,b) = a+ib$.
The trilinear superpotential of the string model is given by $W= \sqrt{2} g[W_1+W_2]$ where,

\begin{align}\label{FNYSUPERPOTENTIAL}
\begin{split}
W_1 = \Bigl[&\Bigl(u^c_{L_1} Q_1 + N^c_{L_1} {L_1}\Bigr) \bar{h_1}
     + \Bigl(d^c_{L_2} Q_2 + e^c_{L_2} {L_2}\Bigr) h_2
     + \Bigl(d^c_{L_3} Q_3 + e^c_{L_3} {L_3}\Bigr) h_3 \\
    & + h_2 \bar{h_1} \bar{\phi_{12}} + \bar{h}_2{h}_1{\phi}_{12}
     + h_3\bar{h_1} \bar{\phi_{13}} + \bar{h}_3{h}_1{\phi}_{13}
     + h_3 \bar{h_2} \phi_{23} + \bar{h}_3{h}_2 \bar{\phi}_{23} \\
    & + \phi_{12}\bar{\phi_{13}}\bar{\phi_{23}} + \bar{\phi}_{12}{\phi}_{13}{\phi}_{23}
     + \bigl(\phi_4 \bar\phi'_4 + \bar{\phi}_4{\phi}'_4\bigr)\phi_1\Bigr],
\end{split}
\end{align}
\begin{align}
\begin{split}
W_2 = &\frac{1}{\sqrt{2}}\Bigl[
    H_1 H_2 \phi_4
    + \bigl(H_3 H_4 + H_5 H_6\bigr)\bar{\phi}_4
    + H_7 H_8\phi'_4+ \bigl(H_{11}+H_{12})(H_{13}+H_{14})\bar{\phi}'_4 \\
  & + \bigl(V_{41}V_{42} + V_{43}V_{44}\bigr)\bar{\phi}_4
    + V_{45}V_{46}\phi_4
    + \bigl(V_{47}V_{48} + V_{49}V_{50}\bigr)\bar{\phi}'_4
    + V_{51}V_{52}\phi'_4
  \Bigr]  \\
  & + \Bigl[
    H_{15}H_{16}\phi'_{56}
    + \bigl(H_{17}H_{18} + H_{21}H_{22}\bigr)\bar{\phi}_{56}
    + H_{19}H_{20}\bar{\phi}'_{56}
  \Bigr]  \\
  &+ \bigl(V_{11}V_{12} + V_{13}V_{14}+V_{19}V_{20}\bigr)\phi_{13} + \bigl(V_{15}+V_{16})(V_{17}+V_{18}\bigr)\phi_{13} \\
  & + \bigl(V_{21}V_{22} + V_{23}V_{24} + V_{29}V_{30}\bigr)\phi_{12}+\bigl(V_{25}+ V_{26})( V_{27}+V_{28}\bigr)\phi_{12}  \\
  & + V_{31}V_{32}\bar{\phi}_{23} + V_{33}V_{34}\phi_{23}
    + H_{29}H_{30}\bar{\phi}_{13} + H_{36}H_{37}\phi_{12}.
\end{split}
\end{align}
  
\subsection{Axions in the FNY model}
For completeness, we first briefly note that the FNY model contains the MI axion, $a_1$. Its properties are not specific to the FNY construction and were discussed more generally in Section~\ref{axionsinstring}. Since its decay constant is of order the string scale and therefore lies well above the intermediate range required for the QCD axion considered here, we do not discuss this state further. The remainder of this section instead focuses on the two additional axion candidates present in the model.

The second of the three axion candidates is associated with the spontaneous breaking of the anomalous Abelian gauge symmetry induced by the cancellation of the Fayet--Iliopoulos term. There are twelve right--moving Abelian gauge symmetries in the FNY model: eight in the observable sector and four in the hidden sector. In the original basis, six of these $U(1)$ factors have vanishing charge trace, while the remaining six have

\begin{equation}
\begin{aligned}
\operatorname{Tr}U(1)_1 &= -24, &
\operatorname{Tr}U(1)_2 &= -30, &
\operatorname{Tr}U(1)_3 &= 18, \\
\operatorname{Tr}U(1)_5 &= 6, &
\operatorname{Tr}U(1)_6 &= 6, &
\operatorname{Tr}U(1)_8 &= 12, 
\end{aligned}
\end{equation}
It is always the case that a change of basis may be performed such that the anomaly is isolated in a single Abelian direction, while the remaining linear combinations are anomaly-free. The anomalous combination is given by

\begin{align}
\begin{split}
    U(1)_A &= k\sum_{j}[TrU(1)_j]U(1)_j  \\
           &= -4U_1-5U_2+3U_3+U_5+U_6+2U_8, 
           \end{split}
\end{align}
where $k=\frac{1}{6}$ in this model. The total charge trace of this combination is
\begin{equation}
    \operatorname{Tr} U(1)_A = 336 .
\end{equation}

To determine the anomalous couplings relevant for the associated axionic degree of freedom, it is also necessary to evaluate the mixed anomalies between $U(1)_A$ and the non-Abelian gauge factors. For the FNY spectrum these are

\begin{align}
    \mathcal{A}_{A\,SU(3)_C^2}
    &\equiv
    \operatorname{Tr}\!\left[Q_A\,T^2_{SU(3)_C}\right]
    = 106, \\
    \mathcal{A}_{A\,SU(3)_H^2}
    &\equiv
    \operatorname{Tr}\!\left[Q_A\,T^2_{SU(3)_H}\right]
    = 84, \\
    \mathcal{A}_{A\,SO(4)_H^2}
    &\equiv
    \operatorname{Tr}\!\left[Q_A\,T^2_{SO(4)_H}\right]
    = 108. 
\end{align}
The non-vanishing $SU(3)_C^2-U(1)_A$ anomaly implies that the associated axionic degree of freedom couples to QCD, making it a possible QCD axion candidate. At the same time, the non-zero mixed anomalies with $SU(3)_H$ and $SO(4)_H$ show that the axion also couples to the hidden sector. Non-perturbative dynamics in these hidden gauge groups can therefore generate additional contributions to the axion potential and mass.

The D-- and F--flatness conditions, Eqs.~(\ref{eq:DFlat}) and
(\ref{eq:FFlat}), do not admit a unique solution in general. For the present discussion, however, the precise choice of flat direction is not essential. The anomalous Fayet--Iliopoulos term fixes the characteristic scale of the required scalar VEVs close to the string scale, and consequently the associated axion decay constant is generically much larger than the scale required for a conventional QCD axion. To illustrate this explicitly, we adopt the flat direction identified in Ref.~\cite{CLEAVER1999135}. For this solution, the F--flatness condition associated with $\phi_1$
requires
\begin{equation}
\bigl \langle F_{\phi_1} \bigr \rangle= \Bigl \langle \frac{\partial{W}}{\partial{\phi_1}} \Bigr \rangle =\bigl \langle \phi_4 \bar{\phi^{'}_4}+\bar{\phi_4} \phi^{'}_4 \bigr \rangle =0.
\end{equation}
This condition, together with the D-flatness conditions, was satisfied by assigning VEVs to the following fields,
\begin{align}
    \begin{split}
    \big|\bigl \langle \alpha \bigr \rangle \big|^2 &= \frac{1}{3}\big|\bigl \langle \phi_{12} \bigr \rangle \big|^2=\big|\bigl \langle \phi_{23} \bigr \rangle \big|^2=\big|\bigl \langle \bar\phi_{56} \bigr \rangle \big|^2, \\
    &=\frac{1}{2}\big|\bigl \langle H_{15} \bigr \rangle \big|^2=\frac{1}{3}\big|\bigl \langle H_{30} \bigr \rangle \big|^2=\big|\bigl \langle H_{31} \bigr \rangle \big|^2 =\frac{1}{2}\big|\bigl \langle H_{38} \bigr \rangle \big|^2,\\
    &=(\big|\bigl \langle \phi_{4} \bigr \rangle \big|^2|+\big|\bigl \langle \phi^{'}_{4} \bigr \rangle \big|^2)-(\big|\bigl \langle \bar\phi_{4} \bigr \rangle \big|^2|+\big|\bigl \langle \bar\phi^{'}_{4} \bigr \rangle \big|^2),
    \end{split}
\end{align}
where $\langle \alpha  \rangle$ is the overall scale. Substituting these VEVs into the anomalous D-flatness condition (\ref{eq:DFlatAn}) gives:

\begin{equation}\label{eq:DFlatAn-FNY}
    \bigl \langle D_A \bigr \rangle= -56 \big| \alpha  \big|^2  + \frac{g_s^2 M^2_{P}\times 336}{192 \pi^2} = 0 ,
\end{equation}
Taking $g_s=0.724$ and $M_P=2.4\times10^{18}\,\mathrm{GeV}$, this equation yields
\begin{align}
\epsilon &\approx 5.35 \times 10^{35}\text{GeV}^2, \\
\big| \alpha  \big|^2 &=9.55 \times 10^{33} \text{GeV}^{2}, \\
\big| \alpha  \big|&=9.77 \times 10^{16} \approx 1 \times 10^{17} \text{GeV}.
\end{align}
The overall scale of the FI-cancelling VEVs is therefore of order
$10^{17}\,\mathrm{GeV}$. Substituting the VEVs and their corresponding
$U(1)_A$ charges into Eq.~(\ref{eq:AxDecay}) gives the axion decay constant
\begin{equation}
    f_{a_2}
    \approx
    6.44\times10^{17}\,\mathrm{GeV}.
\end{equation}
This is several orders of magnitude above the intermediate-scale axion window adopted in this work, and therefore the axion associated with the breaking of $U(1)_A$ does not provide a viable QCD axion candidate. \\

The third class of axion candidates arises from the six left--moving global $U(1)$ symmetries of the FNY model, which we denote by $Q_{1,\ldots,6}$ in order to distinguish them from the right--moving gauge symmetries $U_{1,\ldots,6}$. The mixed anomalies of these currents with $SU(3)_C$ and the hidden--sector non--Abelian gauge groups are given in Table~\ref{tab:Q1Q6-anomalies-FNY}. Table~\ref{tab:Q1Q6-FI-FNY} also indicates whether each global symmetry survives the FI-scale breaking after the addition of an appropriate compensating gauge transformation, according to the 't~Hooft mechanism described in Section~\ref{GlobalU(1)axion}.

\begin{table}[htbp]
    \centering
    \small
    \renewcommand{\arraystretch}{1.3}
    \begin{tabular}{|c|c|c|c|c|}
        \hline
        \textbf{Current}
        & $\mathcal{A}_{C}$
        & $\mathcal{A}_{3H}$
        & $\mathcal{A}_{2H}$
        & $\mathcal{A}_{2H'}$
        \\
        \hline

        $Q_1=Q_{\chi^1\chi^2}$
        & $-\frac{5}{2}$ & $-\frac{3}{2}$ & $-2$ & $-2$
        \\ \hline

        $Q_2=Q_{\chi^3\chi^4}$
        & $-\frac{9}{4}$ & $-\frac{7}{4}$ & $-\frac{7}{4}$ & $-\frac{9}{4}$
        \\ \hline

        $Q_3=Q_{\chi^5\chi^6}$
        & $-\frac{9}{4}$ & $-\frac{7}{4}$ & $-\frac{9}{4}$ & $-2$
        \\ \hline

        $Q_4=Q_{y^3y^6}$
        & $0$ & $0$ & $+\frac{1}{2}$ & $-\frac{1}{2}$
        \\ \hline

        $Q_5=Q_{y^1\omega^6}$
        & $+\frac{1}{4}$ & $-\frac{1}{4}$ & $-\frac{1}{4}$ & $-\frac{1}{4}$
        \\ \hline

        $Q_6=Q_{\omega^1\omega^3}$
        & $-\frac{1}{4}$ & $+\frac{1}{4}$ & $+\frac{1}{4}$ & $-\frac{1}{4}$
        \\

        \hline
    \end{tabular}

    \caption{Mixed non--Abelian anomaly coefficients of the six global
    currents $Q_1$--$Q_6$.}
    \label{tab:Q1Q6-anomalies-FNY}
\end{table}

\begin{table}[htbp]
    \centering
    \small
    \renewcommand{\arraystretch}{2}
    \setlength{\tabcolsep}{4pt}

    \begin{tabularx}{\textwidth}{
        |c|
        >{\raggedright\arraybackslash}p{0.23\textwidth}|
        >{\raggedright\arraybackslash}X|
        c|
    }
        \hline
        \textbf{Current}
        & \textbf{FI-breaking fields}
        & \textbf{Compensating transformation $G_i$}
        & \textbf{FI survival}
        \\
        \hline

        $Q_1$
        &
        $\phi^{23}$, $\bar{\phi}^{56}$, $H_{15}$
        &
         \cellcolor{gray!20}
        &
        No
        \\ \hline

        $Q_2$
        &
        $\phi^{4}$, $\bar{\phi}^{4}$, $H_{30}$, $H_{31}$
        &
        \cellcolor{gray!20}
        &
        No
        \\ \hline

        $Q_3$
        &
        $\phi^{12}$, $\phi'^{4}$, $\bar{\phi}'^{4}$, $H_{38}$
        &
        \cellcolor{gray!20}
        &
        No
        \\ \hline

        $Q_4$
        &
        $\phi^{4}$, $\bar{\phi}^{4}$,
        $\phi'^{4}$, $\bar{\phi}'^{4}$, $H_{15}$
        &
        $\displaystyle
        -\frac{1}{224}U_A
        -\frac{1}{48}U_C
        -\frac{1}{24}U'_1
        -\frac{1}{1200}U'_2
        -\frac{1}{8}U'_3
        +\frac{1}{5600}U'_5$
        &
        Yes
        \\ \hline

        $Q_5$
        &
        $\bar{\phi}^{56}$, $H_{30}$, $H_{31}$
        &
        $\displaystyle
        +\frac{1}{112}U_A
        +\frac{5}{48}U_C
        +\frac{1}{24}U'_1
        +\frac{1}{1200}U'_2
        +\frac{1}{8}U'_3
        -\frac{1}{24}U'_4
        +\frac{11}{8400}U'_5$
        &
        Yes
        \\ \hline

        $Q_6$
        &
        $\bar{\phi}^{56}$, $H_{38}$
        &
        $\displaystyle
        -\frac{1}{224}U_A
        +\frac{1}{12}U_C
        +\frac{1}{24}U'_4
        -\frac{1}{672}U'_5$
        &
        Yes
        \\
        \hline
    \end{tabularx}

    \caption{FI-breaking and survival properties of the six global currents.
    For each surviving current, $\widehat Q_i=Q_i+G_i$ denotes the
    gauge-compensated global symmetry that leaves the FI-scale vacuum invariant.}
    \label{tab:Q1Q6-FI-FNY}
\end{table}

Defining the gauge-compensated symmetries
\begin{equation}
    \widehat Q_i = Q_i+G_i ,
\end{equation}
where $i=1,...,6$ and  $G_i$ is the compensating gauge transformation, Table~\ref{tab:Q1Q6-FI-FNY} shows that only the compensated currents $\widehat Q_4$, $\widehat Q_5$ and $\widehat Q_6$ survive the FI-scale symmetry breaking. Since $\widehat Q_4$ has no mixed anomaly with $SU(3)_C$, a QCD axion must contain a non-zero component of $\widehat Q_5$ and/or $\widehat Q_6$.

Consider a general surviving linear combination
\begin{equation}
    Q_{\mathrm{PQ}}
    =
    c_4\widehat Q_4
    +
    c_5\widehat Q_5
    +
    c_6\widehat Q_6 .
\end{equation}
Its mixed anomalies with the observable and hidden $SU(3)$ groups are
\begin{align}
    \mathcal{A}_{C}
    &=
    \frac{1}{4}(c_5-c_6), \\
    \mathcal{A}_{3H}
    &=
    -\frac{1}{4}(c_5-c_6).
\end{align}
Hence
\begin{equation}
    \mathcal{A}_{3H}
    =
    -\mathcal{A}_{C}.
\end{equation}
It follows that any surviving global symmetry with a non-vanishing QCD anomaly necessarily also possesses a non-vanishing mixed anomaly with the hidden $SU(3)_H$ gauge group. Consequently, no surviving linear combination can couple anomalously to QCD while remaining decoupled from the hidden sector. This is analogous to the situation considered by Halyo in \cite{Halyo:Axions}, where hidden--sector gaugino condensation generates a large axion mass. In particular, Halyo obtains axion masses as large as
\begin{equation}
    m_{a_3}\sim10^5\,\mathrm{GeV}.
\end{equation}
Although the precise mass depends on the hidden--sector condensation scale and supersymmetry-breaking dynamics, the corresponding mixed anomaly in the FNY model presents the same potential obstruction to obtaining a viable QCD axion.
The FNY model contains a hidden $SU(3)_H$ gauge group with five vector-like triplet–antitriplet pairs. Along the chosen Fayet--Iliopoulos cancelling flat direction, nonzero VEVs generate masses for hidden--sector matter through trilinear and higher-order superpotential interactions. In particular, the VEVs of $\phi_{12}$ and $\phi_{23}$ generate two hidden-flavour masses at cubic order, while additional masses may arise from higher-dimensional operators. The resulting reduction in light hidden--sector matter changes the beta-function coefficient and hence the scale at which the hidden gauge coupling becomes strong.
Assuming the two massive flavours have decoupled, the one-loop supersymmetric beta-function coefficient for $SU(3)_H$ is
\begin{equation}
b_0^{3H}=-3N_c+N_f=-9+3=-6.
\end{equation}
The corresponding one-loop strong-coupling scale is
\begin{equation}
\Lambda_{N_f=3}
=
M_s\exp\left[
-\frac{8\pi^2}{6g_H^2(M_s)}
\right].
\end{equation}
Taking $g_H(M_s)=0.724$ and $M_s=2.5\times10^{16}\,\mathrm{GeV}$ gives
\begin{equation}
\Lambda_{N_f=3}\simeq3.1\times10^5 \,\mathrm{GeV}.
\end{equation}

If we instead consider the limiting scenario in which all five hidden flavours acquire masses at or above the reference scale, the low-energy theory becomes pure supersymmetric $SU(3)_H$, with $b_0^{3H}=-9$. The corresponding strong-coupling scale increases to
\begin{equation}
\Lambda_{3H}
=
M_s\exp\left[
-\frac{8\pi^2}{9g_H^2(M_s)}
\right]
\simeq1.35\times10^9\,\mathrm{GeV}.
\end{equation}
 If we additionally assume that hidden--sector condensation spontaneously breaks the Peccei–Quinn symmetry, such that $f_{a_3}\sim\Lambda_{3H}$, Halyo's axion mass relation gives
\begin{equation}
m_{a_3}
\sim\frac{\Lambda_{3H}^3}{M_Pf_{a_3}}
\sim\frac{\Lambda_{3H}^2}{M_P}
\simeq 0.76\,\mathrm{GeV}.
\end{equation}
This estimate is illustrative, as the complete decoupling of hidden--sector matter has not been demonstrated for the chosen flat direction. Furthermore, the identification of the strong-coupling scale with the Peccei–Quinn breaking scale, and the corresponding axion mass estimate, depend on the non-perturbative vacuum and supersymmetry-breaking dynamics. Nevertheless, even in this limiting scenario, the estimated hidden--sector contribution to the axion mass is many orders of magnitude larger than the QCD contribution, and would therefore generally prevent the axion from solving the strong CP problem. Hidden--sector condensation therefore appears to be incompatible with producing viable axions, and motivates the construction of models with suppressed hidden--sector dynamics.

\section{Axions and a Reduced Hidden Gauge Group}\label{sec:redHidSec}
Both the FNY model and the model considered in Refs.~\cite{Halyo:Axions,FARAGGI_SL_NEW} illustrate a general difficulty in realising a QCD axion in free fermionic string constructions. Global symmetries possessing a mixed anomaly with $SU(3)_C$ may also possess mixed anomalies with strongly coupled hidden--sector gauge groups.
If the associated hidden--sector strong coupling scale is sufficiently large, non-perturbative hidden--sector dynamics can generate an additional contribution to the axion potential which dominates over the QCD contribution.
This motivates the consideration of string constructions with reduced hidden sectors, for which any hidden--sector contribution to the axion potential may be substantially suppressed. An example of such a model is defined by the following basis vectors:
\vspace{0.5 em}

\begin{equation}
\begin{aligned}
\bm{1} &= \left\{\psi^{1,2}, \chi^{1,\ldots,6}, y^{1,\ldots,6}, \omega^{1,\ldots,6} \mid \bar{y}^{1,\ldots,6}, \bar{\omega}^{1,\ldots,6}; \bar{\psi}^{1,\ldots,5}, \bar{\eta}^{1,2,3}, \bar{\phi}^{1,\ldots,8}\right\}, \\[4pt]
\bm{S} &= \left\{\psi^{1,2}, \chi^{1,\ldots,6}\right\}, \\[4pt]
\bm{b}_1 &= \left\{\psi^{1,2}, \chi^{1,2}, y^{3,\ldots,6} \mid \bar{y}^{3,\ldots,6}; \bar{\psi}^{1,\ldots,5}, \bar{\eta}^{1}\right\}, \\[4pt]
\bm{b}_2 &= \left\{\psi^{1,2}, \chi^{3,4}, y^{1,2}, \omega^{5,6} \mid \bar{y}^{1,2}, \bar{\omega}^{5,6}; \bar{\psi}^{1,\ldots,5}, \bar{\eta}^{2}\right\}, \\[4pt]
\bm{b}_3 &= \left\{\psi^{1,2}, \chi^{5,6}, \omega^{1,2,3,4} \mid \bar{\omega}^{1,2,3,4}; \bar{\psi}^{1,\ldots,5}, \bar{\eta}^{3}\right\}, \\[4pt]
\bm{b}_4 &= \left\{y^{3,6}, \bar{y}^{3,6}, y^{4}\bar{y}^{4}, y^{2}\bar{y}^{2}, \omega^{6}\bar{\omega}^{6}, \omega^{2,4}, \bar{\omega}^{2,4}, \omega^{3}\bar{\omega}^{3}; \bar{\phi}^{1,3,5,7}\right\}, \\[4pt]
\bm{\alpha} &= \left\{y^{3,6}, \bar{y}^{3,6}, \bar{y}^{1}\bar{\omega}^{5}, \omega^{6}\bar{\omega}^{6}, \bar{\omega}^{2,4}, \omega^{3}\bar{\omega}^{3}; \bar{\psi}^{1,2,3}, \bar{\eta}^{1}, \bar{\phi}^{1,2}\right\}, \\[4pt]
\bm{\gamma} &= \bigl\{y^{3,6}, y^{4}\bar{y}^{4}, y^{5}\bar{y}^{5}, y^{1}\omega^{5}, y^{2}\bar{y}^{2}, \omega^{6}\bar{\omega}^{6}, \omega^{2,4}, \omega^{1}\bar{\omega}^{1}, \omega^{3}\bar{\omega}^{3}; \\
&\qquad \tfrac12\left(\bar{\psi}^{1,\ldots,5}, \bar{\eta}^{1,2,3}, \bar{\phi}^{1,\ldots,4}\right), \bar{\phi}^{5,6}\bigr\}.
\end{aligned}
\end{equation}

This model differs from the FNY model also in that it projects out all untwisted geometric moduli, due to the asymmetrically paired internal fermions. Prior to enhancement, this construction results in the gauge group
\begin{equation}
    \underbrace{SU(3)_C\times SU(2)_L\times U(1)_C\times U(1)_L}
    _{\text{observable } SO(10)\text{ subgroup}}
    \times U(1)_{1\ldots6}
    \times \underbrace{U(1)^{8}}_{\text{Hidden}},
\end{equation}
where the complete reduction of the hidden--sector gauge group is achieved at the cost of retaining a Higgs colour-triplet in the first plane, in line with the analysis in Section \ref{sec:FFF}. 
The following GGSO matrix, (\ref{eq:GGSOMatrixBDF}), was constructed to retain $N=1$ SUSY, a single generation from $\bm{b}_1$, $\bm{b}_2$, and $\bm{b}_3$, and two higgs bi-doublet states, $h_{2,3}$ given by $\chi^{3,4} \bar{\psi}^{4,5} \bar{\eta}^{2}\ket{0}$ and $\chi^{5,6} \bar{\psi}^{4,5} \bar{\eta}^{3}\ket{0}$ respectively. The full spectrum of states is given in Appendix \ref{REDUCEDGGSPECTRUM}.

\begin{equation}\label{eq:GGSOMatrixBDF}
\resizebox{0.90\textwidth}{!}{$\displaystyle
C\left[
\begin{matrix}
\bm{v}_i\\
\bm{v}_j
\end{matrix}
\right]
=
\bordermatrix{
& \mathds{1} & \mathbf{S} & \mathbf{b}_1 & \mathbf{b}_2
& \mathbf{b}_3 & \bm{b}_4 & \bm{\alpha}  & \bm{\gamma} \cr
\mathds{1}
& (~~1,0) & (-1,0) & (-1,0) & (-1,0) & (-1,0) & (-1,0) & (~~1,0) & (~~0,~~1) \cr
\mathbf{S}
& (-1,0) & (-1,0) & (-1,0) & (-1,0) & (-1,0) & (-1,0) & (-1,0)  &(-1,~~0) \cr
\mathbf{b}_1
& (-1,0) & (~~1,0) & (-1,0) & (-1,0) & (-1,0) & (-1,0) & (-1,0) & (-1,~~0) \cr
\mathbf{b}_2
& (-1,0) & (~~1,0) & (-1,0) & (-1,0) & (-1,0) & (-1,0) & (~~1,0) & (~~1,~~0) \cr
\mathbf{b}_3
& (-1,0) & (~~1,0) & (-1,0) & (-1,0) & (-1,0) & (-1,0) & (~~1,0) & (~~1,~~0) \cr
\bm{b}_4
& (-1,0) & (-1,0) & (-1,0) & (-1,0) & (-1,0) & (-1,0) & (~~1,0) & (~~1,~~0) \cr
\bm{\alpha}
& (~~1,0) & (-1,0) & (-1,0) & (~~~1,0) & (~~1,0) & (-1,0) & (-1,0) & (~~1,~~0) \cr
\bm{\gamma}
& (-1,0) & (-1,0) & (~~1,0) & (-1,0) & (-1,0) & (~~1,0) & (-1,0) & (~~0,-1) \cr
},
$}
\end{equation}
where $(a,b) = a+ib$. This model has an enhanced hidden gauge group, coming from the sector
\begin{align}
   \bm{\zeta} &= \bm{1}+\bm{b}_1+\bm{b}_2+\bm{b}_3  , \nonumber \\
        &= \{ \bar{\phi}^{1,\dots,8}\},
\end{align}
where each of the 8 states are combined with the oscillator $\psi^{\mu}$. This enhances the hidden sector to 
\begin{equation}
    SU(2)^{4} \times U(1)^4,
\end{equation}
where
\begin{align}
    U_7 &= J_{\bar{\phi}_2} -  J_{\bar{\phi}_1}, \\
    U_8 &= J_{\bar{\phi}_4} -  J_{\bar{\phi}_3}, \\
    U_9 &= J_{\bar{\phi}_6} +  J_{\bar{\phi}_7}, \\
    U_{10} &= J_{\bar{\phi}_8} -  J_{\bar{\phi}_5},
\end{align}
with
\begin{equation}
    J_{\bar{\phi}_i} =: \bar{\phi}^{i*}\bar{\phi}^{i}.
\end{equation}

The trilinear superpotential of this model is given by 
\begin{align}
W^{(3)}
  &= \sqrt{2}\,g\left[\frac12\bigl(W_1+W_2+W_3\bigr)+W_4\right],
\\[6pt]
W_1
  &= \epsilon_1\Bigl(
       H_{1}H_{2}+H_{3}H_{4}
      +H_{29}H_{33}+H_{30}H_{34}
      \nonumber\\
  &\hspace{3cm}
      +H_{31}H_{35}+H_{32}H_{36}
      \Bigr),
\\[6pt]
W_2
  &= \epsilon_2\Bigl[
       \bigl(H_{93}H_{98}-H_{101}H_{106}\bigr)
      +\bigl(H_{94}H_{97}-H_{102}H_{105}\bigr)
      \nonumber\\
  &\hspace{3cm}
      +\bigl(H_{95}H_{100}-H_{103}H_{108}\bigr)
      +\bigl(H_{96}H_{99}-H_{104}H_{107}\bigr)
      \Bigr],
\\[6pt]
W_3
  &= \epsilon_3 \Bigl(
       H_{37}H_{41}+H_{38}H_{42}
      +H_{39}H_{43}+H_{40}H_{44}
      \Bigr),
\\[6pt]
W_4
  &= \overline{D}_1\Bigl(
        u^c_1d^c_1
       + L_1 Q_1
      \Bigr) +\overline{h}_2\Bigl(
       u^c_2Q_2
      +L_2N^c_2
      \Bigr) +\overline{h}_3\Bigl(
       u^c_3Q_3
      +L_3N^c_3
      \Bigr)
      \nonumber\\
  &\quad +\overline{\phi}_{23}h_2\bar{h}_3
      +\phi_{23}\bar{h}_2h_3
      \nonumber\\
  &\quad +\overline{\phi}'_{46}\Bigl(
       H_{13}H_{18}+H_{14}H_{17}
      +H_{15}H_{20}+H_{16}H_{19}
      \Bigr)
      \nonumber\\
  &\quad +H_{38}\bigl(H_{33}H_{100}-H_{35}H_{108}\bigr)
      \nonumber\\
  &\quad +H_{43}\bigl(H_{93}H_{32}-H_{101}H_{30}\bigr).
\end{align}

\subsection{Axions}
The same analysis as in Section \ref{FNY} can now be applied. In this model, the unique anomalous Abelian symmetry is given by
\begin{equation}
    U(1)_A = 2\left(U_1+U_2+U_3\right)+U_4-U_5-U_6.
\end{equation}
The associated Fayet--Iliopoulos term may be cancelled along the following D-flat direction, which satisfies the D- and F-flatness conditions, Eqs.~(\ref{eq:DFlat}), (\ref{eq:DFlatAn}) and (\ref{eq:FFlat}), arising from the trilinear superpotential:
\begin{align}
|\langle \alpha  \rangle|^2  
  &=\frac{1}{24}|\langle \overline{\phi}_{23}\rangle|^2
   =\frac{1}{24}|\langle \overline{\phi}_{46}\rangle|^2
   =\frac{1}{36}|\langle \overline{\phi}'_{46}\rangle|^2
   \nonumber\\
  &=\frac{1}{48}|\langle H_{30}\rangle|^2
  =\frac{1}{48}|\langle H_{41}\rangle|^2
  =\frac{1}{12}|\langle H_{69}\rangle|^2
   =\frac{1}{12}|\langle H_{70}\rangle|^2
   \nonumber\\
  &=\frac{1}{12}|\langle H_{97}\rangle|^2
   =\frac{1}{48}|\langle H_{98}\rangle|^2
  =\frac{1}{12}|\langle H_{99}\rangle|^2, 
\label{eq:FI-flat-direction-2}
\end{align}
with
\begin{equation}
|\alpha|^2 =
\frac{g^2 M_P^2}{192\pi^2},
\end{equation}
where $g$ is the string coupling and $M_P$ is the
reduced Planck mass. Taking $g=0.724$ gives
\begin{equation}
|\alpha| \simeq 3.99\times10^{16}\ {\rm GeV},
\end{equation}
fixed by the anomalous D-term. The decay constant of the model--dependent axion $a_2$ is obtained from Eq.~(\ref{eq:AxDecay}). Using the $U(1)_A$ charges of the fields acquiring VEVs gives
\begin{equation}
    f_{a_2}^2=\sum_i Q_{A,i}^2|\langle\phi_i\rangle|^2= 438\,|\alpha|^2 ,
\end{equation}
and therefore
\begin{equation}
    f_{a_2}
    = \sqrt{438}\,|\alpha|
    \simeq 8.35\times10^{17}\ {\rm GeV}.
\end{equation}
This lies at the characteristic high scale expected for axions associated with the breaking of an anomalous $U(1)_A$.
Consequently, this axion does not contribute to a phenomenologically viable Peccei--Quinn axion with a decay constant in the desired intermediate scale range.
\\

The remaining axion candidates arise from the six
left--moving global $U(1)$ currents. Their mixed
anomalies with $SU(3)_C$ and the four hidden
$SU(2)_{H_i}$ factors are summarised in
Table~\ref{tab:Q1Q6-axion-test-BDF}.

\begin{table}[htbp]
\centering
\begin{tabular}{|c|c|c|c|c|c|}
\hline
Current
& $\mathcal{A}_C$
& $\mathcal{A}_{H_1}$
& $\mathcal{A}_{H_2}$
& $\mathcal{A}_{H_3}$
& $\mathcal{A}_{H_4}$ \\
\hline

$Q_1=Q_{\chi^1\chi^2}$
& $-3$ & $-5$ & $-4$
& $-\frac{7}{2}$ & $-\frac{7}{2}$ \\
\hline

$Q_2=Q_{\chi^3\chi^4}$
& $-4$ & $-6$ & $-4$
& $-\frac{7}{2}$ & $-\frac{7}{2}$ \\
\hline

$Q_3=Q_{\chi^5\chi^6}$
& $-4$ & $-5$ & $-4$
& $-3$ & $-3$ \\
\hline

$Q_4=Q_{y^3y^6}$
& $-\frac{1}{2}$ & $+\frac{1}{2}$
& $+\frac{1}{2}$ & $-\frac{1}{2}$
& $-\frac{1}{2}$ \\
\hline

$Q_5=Q_{y^1\omega^6}$
& $+\frac{1}{2}$ & $-\frac{1}{2}$
& $-\frac{1}{2}$ & $-\frac{1}{2}$
& $-\frac{1}{2}$ \\
\hline

$Q_6=Q_{\omega^1\omega^3}$
& $0$ & $0$ & $+1$
& $-\frac{1}{2}$ & $-\frac{1}{2}$ \\
\hline

\end{tabular}
\caption{Mixed non--Abelian anomaly coefficients of the
six left--moving currents $Q_1$--$Q_6$ with
$SU(3)_C$ and the four hidden $SU(2)_{H_i}$
gauge factors. The coefficients are evaluated
using $T(\mathbf{3})=T(\mathbf{2})=1/2$.}
\label{tab:Q1Q6-axion-test-BDF}
\end{table}

The behaviour of these currents under FI-scale
symmetry breaking is summarised in
Table~\ref{tab:Q1Q6-FI-survival}.
For each current, a compensating gauge
transformation $G_i$ can be chosen such that
\begin{equation}
\widehat{Q}_i=Q_i+G_i
\end{equation}
leaves all FI-scale VEVs invariant.

\begin{table}[htbp]
\centering
\footnotesize
\renewcommand{\arraystretch}{1.5}
\begin{tabular}{|c|p{0.29\textwidth}|p{0.47\textwidth}|}
\hline
Current & FI-breaking fields
& Compensating gauge transformation $G_i$ \\
\hline

\rule{0pt}{17pt}$Q_1$
&
$\overline{\phi}_{23}$, $H_{30}$,
$H_{41}$, $H_{69}$, $H_{70}$,
$H_{97}$, $H_{98}$, $H_{99}$

&
\raisebox{-5pt}{$\displaystyle
\begin{aligned}
G_1={}&
\frac{1}{6}U_C
-\frac{1}{2}U_1
-\frac{1}{2}U_2
-\frac{3}{2}U_3\\
&+3U_5-T^3_{H_4}
\end{aligned}$}
\\ \hline

\rule{0pt}{17pt}$Q_2$
&
$\overline{\phi}_{46}$, $\overline{\phi}'_{46}$,
$H_{30}$, $H_{41}$, $H_{69}$, $H_{70}$,
$H_{97}$, $H_{98}$, $H_{99}$
&
\raisebox{-5pt}{$\displaystyle
\begin{aligned}
G_2={}&
\frac{1}{6}U_C
+\frac{1}{2}U_1
-\frac{3}{2}U_2
-\frac{3}{2}U_3\\
&+U_4+3U_5+T^3_{H_4}
\end{aligned}$}
\\ \hline

\rule{0pt}{17pt}$Q_3$
&
$H_{30}$, $H_{41}$, $H_{69}$, $H_{70}$,
$H_{97}$, $H_{98}$, $H_{99}$
&
\raisebox{-5pt}{$\displaystyle
\begin{aligned}
G_3={}&
\frac{7}{6}U_C
-\frac{1}{2}U_1
-\frac{3}{2}U_2
-\frac{3}{2}U_3\\
&+3U_5-T^3_{H_4}
\end{aligned}$}
\\ \hline

$Q_4$
&
None
&
$G_4=0$
\\ \hline

$Q_5$
&
$H_{69}$, $H_{70}$
&
$G_5=U_5$
\\ \hline

$Q_6$
&
None
&
$G_6=0$
\\ \hline

\end{tabular}
\caption{FI-breaking fields and compensating gauge
transformations for the six left--moving currents.
Here $U_C$ and $U_i$ denote the corresponding
gauged Abelian generators, while $T^3_{H_4}$
is the Cartan generator of $SU(2)_{H_4}$.
The compensated currents $\widehat{Q}_i$
leave all ten FI-scale VEVs invariant.}
\label{tab:Q1Q6-FI-survival}
\end{table}

Consequently, all six global currents admit compensating gauge
transformations that leave the FI-scale vacuum invariant, with
$Q_4$ and $Q_6$ requiring no compensation. The corresponding
symmetries therefore need not be spontaneously broken by the
cancellation of the anomalous Fayet--Iliopoulos term, and the decay constants associated with these surviving symmetries
are not fixed by the FI scale. Instead, they may
be determined by a lower scale at which the corresponding
global symmetry is subsequently spontaneously broken.

Although the individual QCD-anomalous currents also possess
non-vanishing mixed anomalies with the hidden non--Abelian
gauge factors, an important distinction from the FNY
construction is that a linear combination can be identified
whose mixed anomalies with all four hidden $SU(2)$ factors
vanish. One such candidate Peccei--Quinn current is
\begin{equation}
    Q_{\mathrm{PQ}}
    = \widehat{Q}_2-\widehat{Q}_3+Q_4-\widehat{Q}_5-Q_6.
    \label{eq:PQ-current}
\end{equation}
Its mixed anomaly coefficients are
\begin{align}
    \mathcal{A}_C(Q_{\mathrm{PQ}}) &= -1,\\
    \mathcal{A}_{H_i}(Q_{\mathrm{PQ}}) &= 0,
    \qquad i=1,\ldots,4.
\end{align}

The vanishing hidden non--Abelian anomalies imply that this
current is not directly anomalous under any of the four
hidden $SU(2)$ gauge factors. This avoids the corresponding
hidden--instanton contribution to the axion potential,
which can otherwise dominate over the QCD contribution.
A promising feature of this construction is the existence of
gauge-singlet scalar states that may spontaneously break the
candidate Peccei--Quinn symmetry at an intermediate scale,
rather than at the much higher scale associated with
Fayet--Iliopoulos cancellation.

For example, the massless spectrum contains the
Neveu--Schwarz states
\begin{equation}
    \epsilon_2, \, \epsilon_3,
\end{equation}
which carry $Q_{\mathrm{PQ}}=+1, -1$ respectively.
These states are neutral under the observable and hidden
gauge symmetries, and their VEVs do not affect D--flatness. Consequently, this VEV would spontaneously break the
surviving Peccei--Quinn symmetry at a scale not fixed
by the anomalous D-term. If this breaking occurs at
an intermediate scale,
\begin{equation}
    10^{10}\ {\rm GeV}
    \lesssim v_{\mathrm{PQ}}
    \lesssim 10^{12}\ {\rm GeV},
\end{equation}
the associated axion decay constant could lie within
the phenomenologically preferred range. However, introducing, for example $\langle\epsilon_2\rangle\neq 0$ along the chosen FI direction violates the trilinear F--flatness conditions. In particular, the superpotential contains the coupling $\epsilon_2 H_{93}H_{98}$, giving rise to

\begin{equation}
    \left\langle
    \frac{\partial W^{(3)}}{\partial H_{93}}
    \right\rangle
    =
    \frac{g}{\sqrt{2}}
    \langle\epsilon_2\rangle
    \langle H_{98}\rangle
    \neq 0,
\end{equation}
since $\langle H_{98}\rangle$ is non-vanishing along this direction. Consequently, spontaneous PQ breaking through $\epsilon_2$ requires a different flat direction, potentially involving additional scalar VEVs that restore F-flatness. Alternatively, the PQ symmetry may be broken by another PQ-charged scalar field, such as 
\begin{equation}
    \phi_{46},\, \phi'_{46}.
\end{equation}
Although they are not completely gauge-neutral, each has gauge charges opposite to a field that already acquires an FI-scale VEV. This permits an extension of the original FI direction that preserves D--flatness and satisfies the trilinear F--flatness conditions. For example, taking
\begin{align}
    \langle \phi_{46}\rangle &= v_{\mathrm{PQ}}, \\
    |\langle \bar{\phi}_{46}\rangle|^2 &= 24|\alpha|^2 + |v_{\mathrm{PQ}}|^2,
\end{align}
with all other VEVs unchanged, preserves D--flatness and satisfies the trilinear F--flatness conditions, while spontaneously breaking the surviving PQ symmetry. However, the magnitude of $v_{\mathrm{PQ}}$ remains undetermined by the anomalous D-term. 

In either case, the existence of a suitable vacuum must be established, together with a mechanism that generates and stabilises an intermediate-scale PQ-breaking VEV. This requires further examination of higher-order superpotential interactions, the effects of supersymmetry breaking, and possible non-perturbative contributions to the scalar potential. Furthermore, explicit PQ-breaking interactions must remain sufficiently suppressed to preserve the axionic solution to the strong CP problem.

The model therefore demonstrates the existence of a candidate PQ symmetry with a non-vanishing QCD anomaly and vanishing mixed anomalies with the hidden non-Abelian gauge factors. The proposed extension provides a candidate PQ-breaking direction that preserves D-flatness and trilinear F-flatness, while its higher-order consistency and stabilisation remain to be established.

\section{Conclusion}\label{sec:Conc}
In this paper we have returned to the question 'Can the axions of Standard--like superstring models solve the strong CP problem?' posed by Halyo in the early nineties \cite{Halyo:Axions}. To answer this question we considered the FNY model, put forward at a similar time, as well as a new construction designed to address this question.

There are three main axion--like states that may contribute to the physical axions in a theory. The first of these, the model independent axion, has previously been shown to be inconsistent with the Peccei--Quinn axion due to a decay constant far exceeding that within experimental bounds. 
The second is associated with the anomalous $U(1)_A$ symmetry, which arises in the right--moving part of the model. This axion's decay constant is set by the scale of the Fayet--Iliopoulos term generated by $U(1)_A$ and is therefore much larger than that of the Peccei--Quinn axion. 
The third and most promising axion candidate arises from the left--moving global $U(1)$ symmetries. Through the 't Hooft mechanism, suitable combinations of these symmetries can survive the Fayet--Iliopoulos symmetry breaking scale and, provided they possess a non-vanishing mixed anomaly with the observable $SU(3)_C$ gauge group, can give rise to QCD axion candidates. However, anomalous couplings to hidden--sector gauge groups can generate additional non-perturbative contributions to the axion potential, potentially preventing the axion from solving the strong CP problem. This motivates the construction of Standard--like Models with reduced hidden--sector gauge groups, while preserving the phenomenological requirements of the observable sector.

Standard--like Models in the free fermionic formalism are subject to stringent constraints in their construction, which greatly reduces the size of the solution space. As well as modular invariance and supercurrent preservation, these constraints arise from phenomenological requirements, including the presence of three chiral fermion generations, the survival of an untwisted electroweak Higgs doublet, the preservation of the observable $SU(3)_C \times SU(2)_L$ gauge symmetry, and the requirement of supersymmetry. In this work, we begin a systematic investigation of the construction of Standard--like Models, with particular emphasis on characterising the hidden--sector gauge groups that can be realised while satisfying these constraints. For constructions which preserve all three Higgs doublets, there are only 6 hidden gauge groups prior to enhancement: $SU(3) \times SO(6)\times U(1)^{3}$, $SU(3) \times SO(4)\times U(1)^{4}$, $SU(2) \times SO(6)\times U(1)^{4}$, $SU(2) \times SO(4)\times U(1)^{5}$, $SU(3) \times U(1)^{6}$ and $SU(2)\times U(1)^{7}$. At the cost of projecting at least one Higgs doublet, a further 15 hidden gauge groups can be defined. The complete list is given in Table \ref{tab:hidden-gauge-groups-extendedk1}. We note that although the basis vectors allow for full decomposition to $U(1)^{8}$, enhancements to the hidden--sector gauge group for constructions of this type seem unavoidable. This analysis motivates future work to classify Standard--like constructions by their moduli projection and orbifold action, similar to Pati--Salam \cite{PS-Class} and Flipped SU(5) \cite{FSU5} classifications.

Our analysis of the FNY model identifies several similarities with the model considered previously in the literature \cite{Halyo:Axions}. In particular, the spectrum contains two distinct classes of model--dependent axions associated, respectively, with anomalous gauge symmetries and accidental global symmetries. Neither class yields a phenomenologically viable QCD axion, corresponding to the ‘harmful’ and ‘heavy’ axion scenarios identified in the literature. The axion associated with the anomalous right--moving Abelian gauge symmetry acquires a decay constant set by the scale of Fayet-–Iliopoulos cancellation required by the D-flatness conditions, placing $f_a$ above the conventional axion window. By contrast, the axions associated with the left--moving global $U(1)$ symmetries couple to the hidden gauge sector. Non-perturbative effects arising from hidden--sector gaugino condensation then generate large contributions to their masses, rendering them too heavy to solve the strong CP problem.

While the challenges associated with the axion arising from the anomalous right--moving Abelian gauge symmetry appear difficult to circumvent, the axions associated with accidental global $U(1)$ symmetries offer a more promising possibility. In particular, reducing the size and strong coupling scale of the hidden gauge sector suppresses the non-perturbative effects generated by gaugino condensation, thereby lowering the induced axion mass and improving the prospects for obtaining a phenomenologically viable QCD axion. To this end, a new model is created with hidden gauge group $SU(2)^4_H \times U(1)^4$. Within this model, we identify a candidate Peccei-–Quinn symmetry with a non-vanishing mixed QCD anomaly coefficient of $-1$, while its mixed anomalies with all four hidden non--Abelian gauge factors vanish. This provides a mechanism for avoiding axion mass contributions arising directly from hidden--sector gauge dynamics, while retaining the anomalous coupling to QCD required by the Peccei–-Quinn mechanism. Furthermore, we identify Pecci-Quinn charged scalar fields whose vacuum expectation value could spontaneously break the surviving global symmetry at an intermediate scale, potentially yielding an axion decay constant within the phenomenologically preferred range.
However, the suppression of hidden--sector contributions to the axion potential does not, by itself, provide a mechanism for generating the required Peccei–-Quinn breaking scale. An additional mechanism is therefore needed to generate and stabilise an intermediate-scale vacuum expectation value for the gauge-neutral scalar. Possible mechanisms include higher--order superpotential interactions, radiative corrections arising from supersymmetry breaking, or non-perturbative moduli dynamics. Establishing such a mechanism, while ensuring that additional contributions to the axion potential remain sufficiently suppressed, constitutes an important direction for future work. Although the model presented here possesses a highly reduced hidden--sector gauge group, similar anomaly structures might also be realised in models with larger hidden gauge groups or additional phenomenologically desirable features, such as the projection of all unwanted Higgs colour triplets. Our results therefore demonstrate that suitably structured hidden gauge sectors in Standard--like free fermionic constructions offer a promising framework for realising a phenomenologically viable QCD axion.
\section*{Acknowledgements}
The work of LD is supported in part by STFC grant 2890873, and in part by LIV.INNO grant ST/W006766/1. 
\newpage
\appendix
\newlength{\SpectrumTableWidth}
\newlength{\SpectrumInnerWidth}
\setlength{\SpectrumTableWidth}{\dimexpr\paperwidth-50mm\relax}
\providecommand{\FNYSigned}[2]{\ensuremath{\mathord{#1}\mathord{#2}}}
\newlength{\FNYTableWidth}
\newlength{\FNYInnerWidth}
\setlength{\FNYTableWidth}{\dimexpr\paperwidth-50mm\relax}
\section{FNY Spectrum}\label{FNYSPECTRUM}

\begingroup
\setlength{\tabcolsep}{0.65pt}
\renewcommand{\arraystretch}{1.4}
\fontsize{9.3pt}{10.7pt}\selectfont
\setlength{\FNYInnerWidth}{\dimexpr\FNYTableWidth-34\tabcolsep-7\arrayrulewidth\relax}
\setlength{\LTleft}{\dimexpr\textwidth/2-\FNYTableWidth/2\relax}
\setlength{\LTright}{\dimexpr\textwidth/2-\FNYTableWidth/2\relax}
\setlength{\LTcapwidth}{\FNYTableWidth}
\begin{longtable}{|>{\raggedright\arraybackslash}p{\dimexpr0.1300\FNYInnerWidth\relax}|>{\raggedright\arraybackslash}p{\dimexpr0.0700\FNYInnerWidth\relax}|>{\centering\arraybackslash}p{\dimexpr0.1400\FNYInnerWidth\relax}|>{\centering\arraybackslash}p{\dimexpr0.0395\FNYInnerWidth\relax}>{\centering\arraybackslash}p{\dimexpr0.0395\FNYInnerWidth\relax}>{\centering\arraybackslash}p{\dimexpr0.0395\FNYInnerWidth\relax}>{\centering\arraybackslash}p{\dimexpr0.0395\FNYInnerWidth\relax}>{\centering\arraybackslash}p{\dimexpr0.0395\FNYInnerWidth\relax}>{\centering\arraybackslash}p{\dimexpr0.0395\FNYInnerWidth\relax}>{\centering\arraybackslash}p{\dimexpr0.0395\FNYInnerWidth\relax}>{\centering\arraybackslash}p{\dimexpr0.0395\FNYInnerWidth\relax}|>{\centering\arraybackslash}p{\dimexpr0.1465\FNYInnerWidth\relax}|>{\centering\arraybackslash}p{\dimexpr0.0395\FNYInnerWidth\relax}>{\centering\arraybackslash}p{\dimexpr0.0395\FNYInnerWidth\relax}>{\centering\arraybackslash}p{\dimexpr0.0395\FNYInnerWidth\relax}>{\centering\arraybackslash}p{\dimexpr0.0395\FNYInnerWidth\relax}|>{\centering\arraybackslash}p{\dimexpr0.0395\FNYInnerWidth\relax}|}
\caption{\label{tb:FNY1} The untwisted Neveu-Schwarz scalar states.}\\
\hline
Sector & Name & $SU(3)_C \times SU(2)_L$ & $Q_C$ & $Q_L$ & $Q_1$ & $Q_2$ & $Q_3$ & $Q_4$ & $Q_5$ & $Q_6$ & $SO(4)\times SU(3)$ & $Q_{H}$ & $Q_{7}$ & $Q_{8}$ & $Q_{9}$ & $Q_{A}$\\
\hline
\endfirsthead
\hline
Sector & Name & $SU(3)_C \times SU(2)_L$ & $Q_C$ & $Q_L$ & $Q_1$ & $Q_2$ & $Q_3$ & $Q_4$ & $Q_5$ & $Q_6$ & $SO(4)\times SU(3)$ & $Q_{H}$ & $Q_{7}$ & $Q_{8}$ & $Q_{9}$ & $Q_{A}$\\
\hline
\endhead
\hline\multicolumn{17}{r}{\emph{Continued on next page}}\\
\endfoot
\hline
\endlastfoot
$NS$ & $h_{1} $ & $(1,2)$ & \FNYSigned{\phantom{-}}{0} & \FNYSigned{-}{1} & \FNYSigned{-}{1} & \FNYSigned{\phantom{-}}{0} & \FNYSigned{\phantom{-}}{0} & \FNYSigned{\phantom{-}}{0} & \FNYSigned{\phantom{-}}{0} & \FNYSigned{\phantom{-}}{0} & $(1,1)$ & \FNYSigned{\phantom{-}}{0} & \FNYSigned{\phantom{-}}{0} & \FNYSigned{\phantom{-}}{0} & \FNYSigned{\phantom{-}}{0} & \FNYSigned{\phantom{-}}{4}\\
 & $\bar{h}_{1} $ & $(1,2)$ & \FNYSigned{\phantom{-}}{0} & \FNYSigned{\phantom{-}}{1} & \FNYSigned{\phantom{-}}{1} & \FNYSigned{\phantom{-}}{0} & \FNYSigned{\phantom{-}}{0} & \FNYSigned{\phantom{-}}{0} & \FNYSigned{\phantom{-}}{0} & \FNYSigned{\phantom{-}}{0} & $(1,1)$ & \FNYSigned{\phantom{-}}{0} & \FNYSigned{\phantom{-}}{0} & \FNYSigned{\phantom{-}}{0} & \FNYSigned{\phantom{-}}{0} & \FNYSigned{-}{4}\\
 & $h_{2}$ & $(1,2)$ & \FNYSigned{\phantom{-}}{0} & \FNYSigned{-}{1} & \FNYSigned{\phantom{-}}{0} & \FNYSigned{\phantom{-}}{1} & \FNYSigned{\phantom{-}}{0} & \FNYSigned{\phantom{-}}{0} & \FNYSigned{\phantom{-}}{0} & \FNYSigned{\phantom{-}}{0} & $(1,1)$ & \FNYSigned{\phantom{-}}{0} & \FNYSigned{\phantom{-}}{0} & \FNYSigned{\phantom{-}}{0} & \FNYSigned{\phantom{-}}{0} & \FNYSigned{-}{5}\\
 & $\bar{h}_{2} $ & $(1,2)$ & \FNYSigned{\phantom{-}}{0} & \FNYSigned{\phantom{-}}{1} & \FNYSigned{\phantom{-}}{0} & \FNYSigned{-}{1} & \FNYSigned{\phantom{-}}{0} & \FNYSigned{\phantom{-}}{0} & \FNYSigned{\phantom{-}}{0} & \FNYSigned{\phantom{-}}{0} & $(1,1)$ & \FNYSigned{\phantom{-}}{0} & \FNYSigned{\phantom{-}}{0} & \FNYSigned{\phantom{-}}{0} & \FNYSigned{\phantom{-}}{0} & \FNYSigned{\phantom{-}}{5}\\
 & $h_{3} $ & $(1,2)$ & \FNYSigned{\phantom{-}}{0} & \FNYSigned{-}{1} & \FNYSigned{\phantom{-}}{0} & \FNYSigned{\phantom{-}}{0} & \FNYSigned{-}{1} & \FNYSigned{\phantom{-}}{0} & \FNYSigned{\phantom{-}}{0} & \FNYSigned{\phantom{-}}{0} & $(1,1)$ & \FNYSigned{\phantom{-}}{0} & \FNYSigned{\phantom{-}}{0} & \FNYSigned{\phantom{-}}{0} & \FNYSigned{\phantom{-}}{0} & \FNYSigned{-}{3}\\
\hline
\end{longtable}
\endgroup

\begingroup
\setlength{\tabcolsep}{0.65pt}
\renewcommand{\arraystretch}{1.4}
\fontsize{9.3pt}{10.7pt}\selectfont
\setlength{\FNYInnerWidth}{\dimexpr\FNYTableWidth-34\tabcolsep-7\arrayrulewidth\relax}
\setlength{\LTleft}{\dimexpr\textwidth/2-\FNYTableWidth/2\relax}
\setlength{\LTright}{\dimexpr\textwidth/2-\FNYTableWidth/2\relax}
\setlength{\LTcapwidth}{\FNYTableWidth}
\begin{longtable}{|>{\raggedright\arraybackslash}p{\dimexpr0.1300\FNYInnerWidth\relax}|>{\raggedright\arraybackslash}p{\dimexpr0.0700\FNYInnerWidth\relax}|>{\centering\arraybackslash}p{\dimexpr0.1400\FNYInnerWidth\relax}|>{\centering\arraybackslash}p{\dimexpr0.0395\FNYInnerWidth\relax}>{\centering\arraybackslash}p{\dimexpr0.0395\FNYInnerWidth\relax}>{\centering\arraybackslash}p{\dimexpr0.0395\FNYInnerWidth\relax}>{\centering\arraybackslash}p{\dimexpr0.0395\FNYInnerWidth\relax}>{\centering\arraybackslash}p{\dimexpr0.0395\FNYInnerWidth\relax}>{\centering\arraybackslash}p{\dimexpr0.0395\FNYInnerWidth\relax}>{\centering\arraybackslash}p{\dimexpr0.0395\FNYInnerWidth\relax}>{\centering\arraybackslash}p{\dimexpr0.0395\FNYInnerWidth\relax}|>{\centering\arraybackslash}p{\dimexpr0.1465\FNYInnerWidth\relax}|>{\centering\arraybackslash}p{\dimexpr0.0395\FNYInnerWidth\relax}>{\centering\arraybackslash}p{\dimexpr0.0395\FNYInnerWidth\relax}>{\centering\arraybackslash}p{\dimexpr0.0395\FNYInnerWidth\relax}>{\centering\arraybackslash}p{\dimexpr0.0395\FNYInnerWidth\relax}|>{\centering\arraybackslash}p{\dimexpr0.0395\FNYInnerWidth\relax}|}
\caption{ \label{tb:FNY2}Massless spectrum of observable sector fields for sectors $b_1$, $b_2$, and $b_3$.}\\
\hline
Sector & Name & $SU(3)_C \times SU(2)_L$ & $Q_C$ & $Q_L$ & $Q_1$ & $Q_2$ & $Q_3$ & $Q_4$ & $Q_5$ & $Q_6$ & $SO(4)\times SU(3)$ & $Q_{H}$ & $Q_{7}$ & $Q_{8}$ & $Q_{9}$ & $Q_{A}$\\
\hline
\endfirsthead
\hline
Sector & Name & $SU(3)_C \times SU(2)_L$ & $Q_C$ & $Q_L$ & $Q_1$ & $Q_2$ & $Q_3$ & $Q_4$ & $Q_5$ & $Q_6$ & $SO(4)\times SU(3)$ & $Q_{H}$ & $Q_{7}$ & $Q_{8}$ & $Q_{9}$ & $Q_{A}$\\
\hline
\endhead
\hline\multicolumn{17}{r}{\emph{Continued on next page}}\\
\endfoot
\hline
\endlastfoot
$b_{1}$ & $Q_{1}$ & $(3,2)$ & \FNYSigned{\phantom{-}}{\frac{1}{2}} & \FNYSigned{\phantom{-}}{0} & \FNYSigned{-}{\frac{1}{2}} & \FNYSigned{\phantom{-}}{0} & \FNYSigned{\phantom{-}}{0} & \FNYSigned{\phantom{-}}{\frac{1}{2}} & \FNYSigned{\phantom{-}}{0} & \FNYSigned{\phantom{-}}{0} & $(1,1)$ & \FNYSigned{\phantom{-}}{0} & \FNYSigned{\phantom{-}}{0} & \FNYSigned{\phantom{-}}{0} & \FNYSigned{\phantom{-}}{0} & \FNYSigned{\phantom{-}}{2}\\
 & $L_{1}$ & $(1,2)$ & \FNYSigned{-}{\frac{3}{2}} & \FNYSigned{\phantom{-}}{0} & \FNYSigned{-}{\frac{1}{2}} & \FNYSigned{\phantom{-}}{0} & \FNYSigned{\phantom{-}}{0} & \FNYSigned{\phantom{-}}{\frac{1}{2}} & \FNYSigned{\phantom{-}}{0} & \FNYSigned{\phantom{-}}{0} & $(1,1)$ & \FNYSigned{\phantom{-}}{0} & \FNYSigned{\phantom{-}}{0} & \FNYSigned{\phantom{-}}{0} & \FNYSigned{\phantom{-}}{0} & \FNYSigned{\phantom{-}}{2}\\
 & $u^c_{1}$ & $(\bar{3},1)$ & \FNYSigned{-}{\frac{1}{2}} & \FNYSigned{-}{1} & \FNYSigned{-}{\frac{1}{2}} & \FNYSigned{\phantom{-}}{0} & \FNYSigned{\phantom{-}}{0} & \FNYSigned{-}{\frac{1}{2}} & \FNYSigned{\phantom{-}}{0} & \FNYSigned{\phantom{-}}{0} & $(1,1)$ & \FNYSigned{\phantom{-}}{0} & \FNYSigned{\phantom{-}}{0} & \FNYSigned{\phantom{-}}{0} & \FNYSigned{\phantom{-}}{0} & \FNYSigned{\phantom{-}}{2}\\
 & $d^c_{1}$ & $(\bar{3},1)$ & \FNYSigned{-}{\frac{1}{2}} & \FNYSigned{\phantom{-}}{1} & \FNYSigned{-}{\frac{1}{2}} & \FNYSigned{\phantom{-}}{0} & \FNYSigned{\phantom{-}}{0} & \FNYSigned{-}{\frac{1}{2}} & \FNYSigned{\phantom{-}}{0} & \FNYSigned{\phantom{-}}{0} & $(1,1)$ & \FNYSigned{\phantom{-}}{0} & \FNYSigned{\phantom{-}}{0} & \FNYSigned{\phantom{-}}{0} & \FNYSigned{\phantom{-}}{0} & \FNYSigned{\phantom{-}}{2}\\
\hline
\end{longtable}
\endgroup

\begingroup
\setlength{\tabcolsep}{0.65pt}
\renewcommand{\arraystretch}{1.4}
\fontsize{9.3pt}{10.7pt}\selectfont
\setlength{\FNYInnerWidth}{\dimexpr\FNYTableWidth-34\tabcolsep-7\arrayrulewidth\relax}
\setlength{\LTleft}{\dimexpr\textwidth/2-\FNYTableWidth/2\relax}
\setlength{\LTright}{\dimexpr\textwidth/2-\FNYTableWidth/2\relax}
\setlength{\LTcapwidth}{\FNYTableWidth}
\begin{longtable}{|>{\raggedright\arraybackslash}p{\dimexpr0.1300\FNYInnerWidth\relax}|>{\raggedright\arraybackslash}p{\dimexpr0.0700\FNYInnerWidth\relax}|>{\centering\arraybackslash}p{\dimexpr0.1400\FNYInnerWidth\relax}|>{\centering\arraybackslash}p{\dimexpr0.0395\FNYInnerWidth\relax}>{\centering\arraybackslash}p{\dimexpr0.0395\FNYInnerWidth\relax}>{\centering\arraybackslash}p{\dimexpr0.0395\FNYInnerWidth\relax}>{\centering\arraybackslash}p{\dimexpr0.0395\FNYInnerWidth\relax}>{\centering\arraybackslash}p{\dimexpr0.0395\FNYInnerWidth\relax}>{\centering\arraybackslash}p{\dimexpr0.0395\FNYInnerWidth\relax}>{\centering\arraybackslash}p{\dimexpr0.0395\FNYInnerWidth\relax}>{\centering\arraybackslash}p{\dimexpr0.0395\FNYInnerWidth\relax}|>{\centering\arraybackslash}p{\dimexpr0.1465\FNYInnerWidth\relax}|>{\centering\arraybackslash}p{\dimexpr0.0395\FNYInnerWidth\relax}>{\centering\arraybackslash}p{\dimexpr0.0395\FNYInnerWidth\relax}>{\centering\arraybackslash}p{\dimexpr0.0395\FNYInnerWidth\relax}>{\centering\arraybackslash}p{\dimexpr0.0395\FNYInnerWidth\relax}|>{\centering\arraybackslash}p{\dimexpr0.0395\FNYInnerWidth\relax}|}
\caption{\label{tb:FNY3}Vector-like massless sectors}\\
\hline
Sector & Name & $SU(3)_C \times SU(2)_L$ & $Q_C$ & $Q_L$ & $Q_1$ & $Q_2$ & $Q_3$ & $Q_4$ & $Q_5$ & $Q_6$ & $SO(4)\times SU(3)$ & $Q_{H}$ & $Q_{7}$ & $Q_{8}$ & $Q_{9}$ & $Q_{A}$\\
\hline
\endfirsthead
\hline
Sector & Name & $SU(3)_C \times SU(2)_L$ & $Q_C$ & $Q_L$ & $Q_1$ & $Q_2$ & $Q_3$ & $Q_4$ & $Q_5$ & $Q_6$ & $SO(4)\times SU(3)$ & $Q_{H}$ & $Q_{7}$ & $Q_{8}$ & $Q_{9}$ & $Q_{A}$\\
\hline
\endhead
\hline\multicolumn{17}{r}{\emph{Continued on next page}}\\
\endfoot
\hline
\endlastfoot
$b_{1}+2\beta$ & $V_{1}$ & $(1,1)$ & \FNYSigned{\phantom{-}}{0} & \FNYSigned{\phantom{-}}{0} & \FNYSigned{\phantom{-}}{0} & \FNYSigned{-}{\frac{1}{2}} & \FNYSigned{\phantom{-}}{\frac{1}{2}} & \FNYSigned{\phantom{-}}{\frac{1}{2}} & \FNYSigned{\phantom{-}}{0} & \FNYSigned{\phantom{-}}{0} & $(1,1)$ & \FNYSigned{\phantom{-}}{\frac{3}{2}} & \FNYSigned{\phantom{-}}{\frac{1}{2}} & \FNYSigned{\phantom{-}}{0} & \FNYSigned{\phantom{-}}{0} & \FNYSigned{\phantom{-}}{4}\\
 & $V_{2}$ & $(1,1)$ & \FNYSigned{\phantom{-}}{0} & \FNYSigned{\phantom{-}}{0} & \FNYSigned{\phantom{-}}{0} & \FNYSigned{-}{\frac{1}{2}} & \FNYSigned{\phantom{-}}{\frac{1}{2}} & \FNYSigned{-}{\frac{1}{2}} & \FNYSigned{\phantom{-}}{0} & \FNYSigned{\phantom{-}}{0} & $(1,1)$ & \FNYSigned{-}{\frac{3}{2}} & \FNYSigned{-}{\frac{1}{2}} & \FNYSigned{\phantom{-}}{0} & \FNYSigned{\phantom{-}}{0} & \FNYSigned{\phantom{-}}{4}\\
 & $V_{3}$ & $(1,1)$ & \FNYSigned{\phantom{-}}{0} & \FNYSigned{\phantom{-}}{0} & \FNYSigned{\phantom{-}}{0} & \FNYSigned{-}{\frac{1}{2}} & \FNYSigned{\phantom{-}}{\frac{1}{2}} & \FNYSigned{\phantom{-}}{\frac{1}{2}} & \FNYSigned{\phantom{-}}{0} & \FNYSigned{\phantom{-}}{0} & $(1,\bar{3})$ & \FNYSigned{-}{\frac{1}{2}} & \FNYSigned{\phantom{-}}{\frac{1}{2}} & \FNYSigned{\phantom{-}}{0} & \FNYSigned{\phantom{-}}{0} & \FNYSigned{\phantom{-}}{4}\\
 & $V_{4}$ & $(1,1)$ & \FNYSigned{\phantom{-}}{0} & \FNYSigned{\phantom{-}}{0} & \FNYSigned{\phantom{-}}{0} & \FNYSigned{-}{\frac{1}{2}} & \FNYSigned{\phantom{-}}{\frac{1}{2}} & \FNYSigned{-}{\frac{1}{2}} & \FNYSigned{\phantom{-}}{0} & \FNYSigned{\phantom{-}}{0} & $(1,3)$ & \FNYSigned{\phantom{-}}{\frac{1}{2}} & \FNYSigned{-}{\frac{1}{2}} & \FNYSigned{\phantom{-}}{0} & \FNYSigned{\phantom{-}}{0} & \FNYSigned{\phantom{-}}{4}\\
\hline
\end{longtable}
\endgroup

\begingroup
\setlength{\tabcolsep}{0.65pt}
\renewcommand{\arraystretch}{1.4}
\fontsize{9.3pt}{10.7pt}\selectfont
\setlength{\FNYInnerWidth}{\dimexpr\FNYTableWidth-34\tabcolsep-7\arrayrulewidth\relax}
\setlength{\LTleft}{\dimexpr\textwidth/2-\FNYTableWidth/2\relax}
\setlength{\LTright}{\dimexpr\textwidth/2-\FNYTableWidth/2\relax}
\setlength{\LTcapwidth}{\FNYTableWidth}
\begin{longtable}{|>{\raggedright\arraybackslash}p{\dimexpr0.1300\FNYInnerWidth\relax}|>{\raggedright\arraybackslash}p{\dimexpr0.0700\FNYInnerWidth\relax}|>{\centering\arraybackslash}p{\dimexpr0.1400\FNYInnerWidth\relax}|>{\centering\arraybackslash}p{\dimexpr0.0395\FNYInnerWidth\relax}>{\centering\arraybackslash}p{\dimexpr0.0395\FNYInnerWidth\relax}>{\centering\arraybackslash}p{\dimexpr0.0395\FNYInnerWidth\relax}>{\centering\arraybackslash}p{\dimexpr0.0395\FNYInnerWidth\relax}>{\centering\arraybackslash}p{\dimexpr0.0395\FNYInnerWidth\relax}>{\centering\arraybackslash}p{\dimexpr0.0395\FNYInnerWidth\relax}>{\centering\arraybackslash}p{\dimexpr0.0395\FNYInnerWidth\relax}>{\centering\arraybackslash}p{\dimexpr0.0395\FNYInnerWidth\relax}|>{\centering\arraybackslash}p{\dimexpr0.1465\FNYInnerWidth\relax}|>{\centering\arraybackslash}p{\dimexpr0.0395\FNYInnerWidth\relax}>{\centering\arraybackslash}p{\dimexpr0.0395\FNYInnerWidth\relax}>{\centering\arraybackslash}p{\dimexpr0.0395\FNYInnerWidth\relax}>{\centering\arraybackslash}p{\dimexpr0.0395\FNYInnerWidth\relax}|>{\centering\arraybackslash}p{\dimexpr0.0395\FNYInnerWidth\relax}|}
\caption{\label{tb:FNY4} Massless sectors with hidden sector componants}\\
\hline
Sector & Name & $SU(3)_C \times SU(2)_L$ & $Q_C$ & $Q_L$ & $Q_1$ & $Q_2$ & $Q_3$ & $Q_4$ & $Q_5$ & $Q_6$ & $SO(4)\times SU(3)$ & $Q_{H}$ & $Q_{7}$ & $Q_{8}$ & $Q_{9}$ & $Q_{A}$\\
\hline
\endfirsthead
\hline
Sector & Name & $SU(3)_C \times SU(2)_L$ & $Q_C$ & $Q_L$ & $Q_1$ & $Q_2$ & $Q_3$ & $Q_4$ & $Q_5$ & $Q_6$ & $SO(4)\times SU(3)$ & $Q_{H}$ & $Q_{7}$ & $Q_{8}$ & $Q_{9}$ & $Q_{A}$\\
\hline
\endhead
\hline\multicolumn{17}{r}{\emph{Continued on next page}}\\
\endfoot
\hline
\endlastfoot
$\pm\beta$ & $H_{1}$ & $(1,1)$ & \FNYSigned{\phantom{-}}{\frac{3}{4}} & \FNYSigned{\phantom{-}}{\frac{1}{2}} & \FNYSigned{\phantom{-}}{\frac{1}{4}} & \FNYSigned{\phantom{-}}{\frac{1}{4}} & \FNYSigned{\phantom{-}}{\frac{1}{4}} & \FNYSigned{-}{\frac{1}{2}} & \FNYSigned{\phantom{-}}{\frac{1}{2}} & \FNYSigned{\phantom{-}}{0} & $(2,1)$ & \FNYSigned{\phantom{-}}{\frac{3}{4}} & \FNYSigned{\phantom{-}}{\frac{1}{4}} & \FNYSigned{\phantom{-}}{0} & \FNYSigned{\phantom{-}}{0} & \FNYSigned{-}{1}\\
 & $H_{2}$ & $(1,1)$ & \FNYSigned{-}{\frac{3}{4}} & \FNYSigned{-}{\frac{1}{2}} & \FNYSigned{-}{\frac{1}{4}} & \FNYSigned{-}{\frac{1}{4}} & \FNYSigned{-}{\frac{1}{4}} & \FNYSigned{-}{\frac{1}{2}} & \FNYSigned{-}{\frac{1}{2}} & \FNYSigned{\phantom{-}}{0} & $(2,1)$ & \FNYSigned{-}{\frac{3}{4}} & \FNYSigned{-}{\frac{1}{4}} & \FNYSigned{\phantom{-}}{0} & \FNYSigned{\phantom{-}}{0} & \FNYSigned{\phantom{-}}{1}\\
\hline
$I\pm\beta$ & $H_{3}$ & $(1,1)$ & \FNYSigned{\phantom{-}}{\frac{3}{4}} & \FNYSigned{\phantom{-}}{\frac{1}{2}} & \FNYSigned{\phantom{-}}{\frac{1}{4}} & \FNYSigned{\phantom{-}}{\frac{1}{4}} & \FNYSigned{\phantom{-}}{\frac{1}{4}} & \FNYSigned{\phantom{-}}{\frac{1}{2}} & \FNYSigned{\phantom{-}}{\frac{1}{2}} & \FNYSigned{\phantom{-}}{0} & $(1,1)$ & \FNYSigned{-}{\frac{3}{4}} & \FNYSigned{-}{\frac{1}{4}} & \FNYSigned{-}{\frac{1}{2}} & \FNYSigned{\phantom{-}}{\frac{1}{2}} & \FNYSigned{-}{2}\\
 & $H_{4}$ & $(1,1)$ & \FNYSigned{-}{\frac{3}{4}} & \FNYSigned{-}{\frac{1}{2}} & \FNYSigned{-}{\frac{1}{4}} & \FNYSigned{-}{\frac{1}{4}} & \FNYSigned{-}{\frac{1}{4}} & \FNYSigned{\phantom{-}}{\frac{1}{2}} & \FNYSigned{-}{\frac{1}{2}} & \FNYSigned{\phantom{-}}{0} & $(1,1)$ & \FNYSigned{\phantom{-}}{\frac{3}{4}} & \FNYSigned{\phantom{-}}{\frac{1}{4}} & \FNYSigned{\phantom{-}}{\frac{1}{2}} & \FNYSigned{-}{\frac{1}{2}} & \FNYSigned{\phantom{-}}{2}\\
\hline
\end{longtable}
\endgroup

\newpage
\section{Reduced Hidden Gauge Group Model Spectrum}\label{REDUCEDGGSPECTRUM}
\begingroup
\setlength{\tabcolsep}{0.65pt}
\renewcommand{\arraystretch}{1.4}
\fontsize{9.3pt}{10.7pt}\selectfont
\setlength{\SpectrumInnerWidth}{\dimexpr\SpectrumTableWidth-34\tabcolsep-8\arrayrulewidth\relax}
\setlength{\LTleft}{\dimexpr\textwidth/2-\SpectrumTableWidth/2\relax}
\setlength{\LTright}{\dimexpr\textwidth/2-\SpectrumTableWidth/2\relax}
\setlength{\LTcapwidth}{\SpectrumTableWidth}
\begin{longtable}{|>{\raggedright\arraybackslash}p{\dimexpr.142\SpectrumInnerWidth\relax}|>{\raggedright\arraybackslash}p{\dimexpr.075\SpectrumInnerWidth\relax}|>{\centering\arraybackslash}p{\dimexpr.187\SpectrumInnerWidth\relax}|>{\centering\arraybackslash}p{\dimexpr.034\SpectrumInnerWidth\relax}>{\centering\arraybackslash}p{\dimexpr.034\SpectrumInnerWidth\relax}>{\centering\arraybackslash}p{\dimexpr.034\SpectrumInnerWidth\relax}>{\centering\arraybackslash}p{\dimexpr.034\SpectrumInnerWidth\relax}>{\centering\arraybackslash}p{\dimexpr.034\SpectrumInnerWidth\relax}>{\centering\arraybackslash}p{\dimexpr.034\SpectrumInnerWidth\relax}>{\centering\arraybackslash}p{\dimexpr.034\SpectrumInnerWidth\relax}>{\centering\arraybackslash}p{\dimexpr.034\SpectrumInnerWidth\relax}|>{\centering\arraybackslash}p{\dimexpr.12\SpectrumInnerWidth\relax}|>{\centering\arraybackslash}p{\dimexpr.0425\SpectrumInnerWidth\relax}>{\centering\arraybackslash}p{\dimexpr.0425\SpectrumInnerWidth\relax}>{\centering\arraybackslash}p{\dimexpr.0425\SpectrumInnerWidth\relax}>{\centering\arraybackslash}p{\dimexpr.0425\SpectrumInnerWidth\relax}|>{\centering\arraybackslash}p{\dimexpr.034\SpectrumInnerWidth\relax}|}
\caption{Untwisted Neveu--Schwarz states.\label{tab:trip_untwisted_NS}}\\
\hline
\textbf{Sector} & \textbf{Name} & $SU(3)_C\!\times\!SU(2)_L$ & $Q_C$ & $Q_L$ & $U_1$ & $U_2$ & $U_3$ & $U_4$ & $U_5$ & $U_6$ & $SU(2)_H^4$ & $U_7$ & $U_8$ & $U_9$ & $U_{10}$ & $Q_A$ \\
\hline
\endfirsthead
\caption[]{Untwisted Neveu--Schwarz states (continued).}\\
\hline
\textbf{Sector} & \textbf{Name} & $SU(3)_C\!\times\!SU(2)_L$ & $Q_C$ & $Q_L$ & $U_1$ & $U_2$ & $U_3$ & $U_4$ & $U_5$ & $U_6$ & $SU(2)_H^4$ & $X_1$ & $X_2$ & $X_3$ & $X_4$ & $Q_A$ \\
\hline
\endhead
\hline\multicolumn{17}{r}{\emph{Continued on next page}}\\
\endfoot
\hline
\endlastfoot

 $\mathrm{NS}$ & $D_1$ & $(\mathbf{3},\mathbf{1})$ & $-1$ & $\phantom{-}0$ & $\phantom{-}1$ & $\phantom{-}0$ & $\phantom{-}0$ & $\phantom{-}0$ & $\phantom{-}0$ & $\phantom{-}0$ & $(1,1,1,1)$ & $\phantom{-}0$ & $\phantom{-}0$ & $\phantom{-}0$ & $\phantom{-}0$  & $\phantom{-}2$ \\
 & $\overline{D}_1$ & $(\overline{\mathbf{3}},\mathbf{1})$ & $\phantom{-}1$ & $\phantom{-}0$ & $-1$ & $\phantom{-}0$ & $\phantom{-}0$ & $\phantom{-}0$ & $\phantom{-}0$ & $\phantom{-}0$ & $(1,1,1,1)$ & $\phantom{-}0$ & $\phantom{-}0$ & $\phantom{-}0$ & $\phantom{-}0$  & $-2$ \\
& $h_2$  & $(\mathbf{1},\mathbf{2})$ & $\phantom{-}0$ & $-1$ & $\phantom{-}0$ & $\phantom{-}1$ & $\phantom{-}0$ & $\phantom{-}0$ & $\phantom{-}0$ & $\phantom{-}0$ & $(1,1,1,1)$ & $\phantom{-}0$ & $\phantom{-}0$ & $\phantom{-}0$ & $\phantom{-}0$  & $\phantom{-}2$ \\
& $\overline{h}_2$ & $(\mathbf{1},\mathbf{2})$ & $\phantom{-}0$ & $\phantom{-}1$ & $\phantom{-}0$ & $-1$ & $\phantom{-}0$ & $\phantom{-}0$ & $\phantom{-}0$ & $\phantom{-}0$ & $(1,1,1,1)$ & $\phantom{-}0$ & $\phantom{-}0$ & $\phantom{-}0$ & $\phantom{-}0$  & $-2$ \\
& $h_3$ & $(\mathbf{1},\mathbf{2})$ & $\phantom{-}0$ & $-1$ & $\phantom{-}0$ & $\phantom{-}0$ & $\phantom{-}1$ & $\phantom{-}0$ & $\phantom{-}0$ & $\phantom{-}0$ & $(1,1,1,1)$ & $\phantom{-}0$ & $\phantom{-}0$ & $\phantom{-}0$ & $\phantom{-}0$  & $\phantom{-}2$ \\
& $\overline{h}_3$ & $(\mathbf{1},\mathbf{2})$ & $\phantom{-}0$ & $\phantom{-}1$ & $\phantom{-}0$ & $\phantom{-}0$ & $-1$ & $\phantom{-}0$ & $\phantom{-}0$ & $\phantom{-}0$ & $(1,1,1,1)$ & $\phantom{-}0$ & $\phantom{-}0$ & $\phantom{-}0$ & $\phantom{-}0$  & $-2$ \\
& $\overline{\phi}_{23}$ & $(\mathbf{1},\mathbf{1})$ & $\phantom{-}0$ & $\phantom{-}0$ & $\phantom{-}0$ & $-1$ & $\phantom{-}1$ & $\phantom{-}0$ & $\phantom{-}0$ & $\phantom{-}0$ & $(1,1,1,1)$ & $\phantom{-}0$ & $\phantom{-}0$ & $\phantom{-}0$ & $\phantom{-}0$  & $\phantom{-}0$ \\
\end{longtable}
\endgroup

\begingroup
\setlength{\tabcolsep}{0.65pt}
\renewcommand{\arraystretch}{1.4}
\fontsize{9.3pt}{10.7pt}\selectfont
\setlength{\SpectrumInnerWidth}{\dimexpr\SpectrumTableWidth-34\tabcolsep-8\arrayrulewidth\relax}
\setlength{\LTleft}{\dimexpr\textwidth/2-\SpectrumTableWidth/2\relax}
\setlength{\LTright}{\dimexpr\textwidth/2-\SpectrumTableWidth/2\relax}
\setlength{\LTcapwidth}{\SpectrumTableWidth}
\begin{longtable}{|>{\raggedright\arraybackslash}p{\dimexpr.142\SpectrumInnerWidth\relax}|>{\raggedright\arraybackslash}p{\dimexpr.075\SpectrumInnerWidth\relax}|>{\centering\arraybackslash}p{\dimexpr.187\SpectrumInnerWidth\relax}|>{\centering\arraybackslash}p{\dimexpr.034\SpectrumInnerWidth\relax}>{\centering\arraybackslash}p{\dimexpr.034\SpectrumInnerWidth\relax}>{\centering\arraybackslash}p{\dimexpr.034\SpectrumInnerWidth\relax}>{\centering\arraybackslash}p{\dimexpr.034\SpectrumInnerWidth\relax}>{\centering\arraybackslash}p{\dimexpr.034\SpectrumInnerWidth\relax}>{\centering\arraybackslash}p{\dimexpr.034\SpectrumInnerWidth\relax}>{\centering\arraybackslash}p{\dimexpr.034\SpectrumInnerWidth\relax}>{\centering\arraybackslash}p{\dimexpr.034\SpectrumInnerWidth\relax}|>{\centering\arraybackslash}p{\dimexpr.12\SpectrumInnerWidth\relax}|>{\centering\arraybackslash}p{\dimexpr.0425\SpectrumInnerWidth\relax}>{\centering\arraybackslash}p{\dimexpr.0425\SpectrumInnerWidth\relax}>{\centering\arraybackslash}p{\dimexpr.0425\SpectrumInnerWidth\relax}>{\centering\arraybackslash}p{\dimexpr.0425\SpectrumInnerWidth\relax}|>{\centering\arraybackslash}p{\dimexpr.034\SpectrumInnerWidth\relax}|}
\caption{Three observable-sector generations.\label{tab:trip_three_generations}}\\
\hline
\textbf{Sector} & \textbf{Name} & $SU(3)_C\!\times\!SU(2)_L$ & $Q_C$ & $Q_L$ & $U_1$ & $U_2$ & $U_3$ & $U_4$ & $U_5$ & $U_6$ & $SU(2)_H^4$ & $U_7$ & $U_8$ & $U_9$ & $U_{10}$ & $Q_A$ \\
\hline
\endfirsthead
\caption[]{Three observable-sector generations (continued).}\\
\hline
\textbf{Sector} & \textbf{Name} & $SU(3)_C\!\times\!SU(2)_L$ & $Q_C$ & $Q_L$ & $U_1$ & $U_2$ & $U_3$ & $U_4$ & $U_5$ & $U_6$ & $SU(2)_H^4$ & $U_7$ & $U_8$ & $U_9$ & $U_{10}$ & $Q_A$ \\
\hline
\endhead
\hline\multicolumn{17}{r}{\emph{Continued on next page}}\\
\endfoot
\hline
\endlastfoot
$b_1$ & $Q_1$ & $(\mathbf{3},\mathbf{2})$ & $\phantom{-}\frac{1}{2}$ & $\phantom{-}0$ & $\phantom{-}\frac{1}{2}$ & $\phantom{-}0$ & $\phantom{-}0$ & $\phantom{-}\frac{1}{2}$ & $\phantom{-}0$ & $\phantom{-}0$ & $(1,1,1,1)$ & $\phantom{-}0$ & $\phantom{-}0$ & $\phantom{-}0$ & $\phantom{-}0$  & $\phantom{-}\frac{3}{2}$ \\
& $L_1$ & $(\mathbf{1},\mathbf{2})$ & $-\frac{3}{2}$ & $\phantom{-}0$ & $\phantom{-}\frac{1}{2}$ & $\phantom{-}0$ & $\phantom{-}0$ & $-\frac{1}{2}$ & $\phantom{-}0$ & $\phantom{-}0$ & $(1,1,1,1)$ & $\phantom{-}0$ & $\phantom{-}0$ & $\phantom{-}0$ & $\phantom{-}0$  & $\phantom{-}\frac{1}{2}$ \\
 & $u^c_1$ & $(\overline{\mathbf{3}},\mathbf{1})$ & $-\frac{1}{2}$ & $-1$ & $\phantom{-}\frac{1}{2}$ & $\phantom{-}0$ & $\phantom{-}0$ & $-\frac{1}{2}$ & $\phantom{-}0$ & $\phantom{-}0$ & $(1,1,1,1)$ & $\phantom{-}0$ & $\phantom{-}0$ & $\phantom{-}0$ & $\phantom{-}0$  & $\phantom{-}\frac{1}{2}$ \\
  & $d^c_1$ & $(\overline{\mathbf{3}},\mathbf{1})$ & $-\frac{1}{2}$ & $\phantom{-}1$ & $\phantom{-}\frac{1}{2}$ & $\phantom{-}0$ & $\phantom{-}0$ & $\phantom{-}\frac{1}{2}$ & $\phantom{-}0$ & $\phantom{-}0$ & $(1,1,1,1)$ & $\phantom{-}0$ & $\phantom{-}0$ & $\phantom{-}0$ & $\phantom{-}0$  & $\phantom{-}\frac{3}{2}$ \\
 & $e^c_1$ & $(\mathbf{1},\mathbf{1})$ & $\phantom{-}\frac{3}{2}$ & $\phantom{-}1$ & $\phantom{-}\frac{1}{2}$ & $\phantom{-}0$ & $\phantom{-}0$ & $-\frac{1}{2}$ & $\phantom{-}0$ & $\phantom{-}0$ & $(1,1,1,1)$ & $\phantom{-}0$ & $\phantom{-}0$ & $\phantom{-}0$ & $\phantom{-}0$  & $\phantom{-}\frac{1}{2}$ \\
 & $N^c_1$ & $(\mathbf{1},\mathbf{1})$ & $\phantom{-}\frac{3}{2}$ & $-1$ & $\phantom{-}\frac{1}{2}$ & $\phantom{-}0$ & $\phantom{-}0$ & $\phantom{-}\frac{1}{2}$ & $\phantom{-}0$ & $\phantom{-}0$ & $(1,1,1,1)$ & $\phantom{-}0$ & $\phantom{-}0$ & $\phantom{-}0$ & $\phantom{-}0$  & $\phantom{-}\frac{3}{2}$ \\
\end{longtable}
\endgroup

\begingroup
\setlength{\tabcolsep}{0.65pt}
\renewcommand{\arraystretch}{1.4}
\fontsize{9.3pt}{10.7pt}\selectfont
\setlength{\SpectrumInnerWidth}{\dimexpr\SpectrumTableWidth-34\tabcolsep-8\arrayrulewidth\relax}
\setlength{\LTleft}{\dimexpr\textwidth/2-\SpectrumTableWidth/2\relax}
\setlength{\LTright}{\dimexpr\textwidth/2-\SpectrumTableWidth/2\relax}
\setlength{\LTcapwidth}{\SpectrumTableWidth}
\begin{longtable}{|>{\raggedright\arraybackslash}p{\dimexpr.142\SpectrumInnerWidth\relax}|>{\raggedright\arraybackslash}p{\dimexpr.075\SpectrumInnerWidth\relax}|>{\centering\arraybackslash}p{\dimexpr.187\SpectrumInnerWidth\relax}|>{\centering\arraybackslash}p{\dimexpr.034\SpectrumInnerWidth\relax}>{\centering\arraybackslash}p{\dimexpr.034\SpectrumInnerWidth\relax}>{\centering\arraybackslash}p{\dimexpr.034\SpectrumInnerWidth\relax}>{\centering\arraybackslash}p{\dimexpr.034\SpectrumInnerWidth\relax}>{\centering\arraybackslash}p{\dimexpr.034\SpectrumInnerWidth\relax}>{\centering\arraybackslash}p{\dimexpr.034\SpectrumInnerWidth\relax}>{\centering\arraybackslash}p{\dimexpr.034\SpectrumInnerWidth\relax}>{\centering\arraybackslash}p{\dimexpr.034\SpectrumInnerWidth\relax}|>{\centering\arraybackslash}p{\dimexpr.12\SpectrumInnerWidth\relax}|>{\centering\arraybackslash}p{\dimexpr.0425\SpectrumInnerWidth\relax}>{\centering\arraybackslash}p{\dimexpr.0425\SpectrumInnerWidth\relax}>{\centering\arraybackslash}p{\dimexpr.0425\SpectrumInnerWidth\relax}>{\centering\arraybackslash}p{\dimexpr.0425\SpectrumInnerWidth\relax}|>{\centering\arraybackslash}p{\dimexpr.034\SpectrumInnerWidth\relax}|}
\caption{Mixed sector states.\label{tab:trip_vector_like_and_M}}\\
\hline
\textbf{Sector} & \textbf{Name} & $SU(3)_C\!\times\!SU(2)_L$ & $Q_C$ & $Q_L$ & $U_1$ & $U_2$ & $U_3$ & $U_4$ & $U_5$ & $U_6$ & $SU(2)_H^4$ & $U_7$ & $U_8$ & $U_9$ & $U_{10}$ & $Q_A$ \\
\hline
\endfirsthead
\caption[]{Mixed sector states (continued).}\\
\hline
\textbf{Sector} & \textbf{Name} & $SU(3)_C\!\times\!SU(2)_L$ & $Q_C$ & $Q_L$ & $U_1$ & $U_2$ & $U_3$ & $U_4$ & $U_5$ & $U_6$ & $SU(2)_H^4$ & $U_7$ & $U_8$ & $U_9$ & $U_{10}$ & $Q_A$ \\
\hline
\endhead
\hline\multicolumn{17}{r}{\emph{Continued on next page}}\\
\endfoot
\hline
\endlastfoot
$b_1+\alpha$ & $H_1$ & $(\mathbf{1},\mathbf{2})$ & $\phantom{-}0$ & $\phantom{-}0$ & $\phantom{-}0$ & $\phantom{-}0$ & $\phantom{-}0$ & $\phantom{-}0$ & $\phantom{-}\frac{1}{2}$ & $\phantom{-}\frac{1}{2}$ & $(1,1,1,1)$ & $-1$ & $\phantom{-}0$ & $\phantom{-}0$ & $\phantom{-}0$  & $-1$ \\
 & $H_2$ & $(\mathbf{1},\mathbf{2})$ & $\phantom{-}0$ & $\phantom{-}0$ & $\phantom{-}0$ & $\phantom{-}0$ & $\phantom{-}0$ & $\phantom{-}0$ & $-\frac{1}{2}$ & $-\frac{1}{2}$ & $(1,1,1,1)$ & $\phantom{-}1$ & $\phantom{-}0$ & $\phantom{-}0$ & $\phantom{-}0$  & $\phantom{-}1$ \\
 & $H_3$ & $(\mathbf{1},\mathbf{2})$ & $\phantom{-}0$ & $\phantom{-}0$ & $\phantom{-}0$ & $\phantom{-}0$ & $\phantom{-}0$ & $\phantom{-}0$ & $\phantom{-}\frac{1}{2}$ & $\phantom{-}\frac{1}{2}$ & $(1,1,1,1)$ & $\phantom{-}1$ & $\phantom{-}0$ & $\phantom{-}0$ & $\phantom{-}0$  & $-1$ \\
 &$H_4$ & $(\mathbf{1},\mathbf{2})$ & $\phantom{-}0$ & $\phantom{-}0$ & $\phantom{-}0$ & $\phantom{-}0$ & $\phantom{-}0$ & $\phantom{-}0$ & $-\frac{1}{2}$ & $-\frac{1}{2}$ & $(1,1,1,1)$ & $-1$ & $\phantom{-}0$ & $\phantom{-}0$ & $\phantom{-}0$  & $\phantom{-}1$ \\
\hline
$S+b_1+b_2$ & $H_5$ & $(\mathbf{1},\mathbf{1})$ & $\phantom{-}\frac{3}{4}$ & $\phantom{-}\frac{1}{2}$ & $-\frac{1}{4}$ & $-\frac{1}{4}$ & $\phantom{-}\frac{1}{4}$ & $\phantom{-}\frac{1}{2}$ & $-\frac{1}{2}$ & $\phantom{-}0$ & $(2,1,1,1)$ & $\phantom{-}0$ & $\phantom{-}0$ & $-\frac{1}{2}$ & $-\frac{1}{2}$  & $\phantom{-}\frac{1}{2}$ \\
 $+\gamma\,(+\zeta)$& $H_6$ & $(\mathbf{1},\mathbf{1})$ & $\phantom{-}\frac{3}{4}$ & $\phantom{-}\frac{1}{2}$ & $-\frac{1}{4}$ & $-\frac{1}{4}$ & $\phantom{-}\frac{1}{4}$ & $\phantom{-}\frac{1}{2}$ & $-\frac{1}{2}$ & $\phantom{-}0$ & $(1,2,1,1)$ & $\phantom{-}0$ & $\phantom{-}0$ & $\phantom{-}\frac{1}{2}$ & $\phantom{-}\frac{1}{2}$  & $\phantom{-}\frac{1}{2}$ \\
\hline
\end{longtable}
\endgroup

\begingroup
\setlength{\tabcolsep}{0.65pt}
\renewcommand{\arraystretch}{1.4}
\fontsize{9.3pt}{10.7pt}\selectfont
\setlength{\SpectrumInnerWidth}{\dimexpr\SpectrumTableWidth-34\tabcolsep-8\arrayrulewidth\relax}
\setlength{\LTleft}{\dimexpr\textwidth/2-\SpectrumTableWidth/2\relax}
\setlength{\LTright}{\dimexpr\textwidth/2-\SpectrumTableWidth/2\relax}
\setlength{\LTcapwidth}{\SpectrumTableWidth}
\begin{longtable}{|>{\raggedright\arraybackslash}p{\dimexpr.142\SpectrumInnerWidth\relax}|>{\raggedright\arraybackslash}p{\dimexpr.075\SpectrumInnerWidth\relax}|>{\centering\arraybackslash}p{\dimexpr.187\SpectrumInnerWidth\relax}|>{\centering\arraybackslash}p{\dimexpr.034\SpectrumInnerWidth\relax}>{\centering\arraybackslash}p{\dimexpr.034\SpectrumInnerWidth\relax}>{\centering\arraybackslash}p{\dimexpr.034\SpectrumInnerWidth\relax}>{\centering\arraybackslash}p{\dimexpr.034\SpectrumInnerWidth\relax}>{\centering\arraybackslash}p{\dimexpr.034\SpectrumInnerWidth\relax}>{\centering\arraybackslash}p{\dimexpr.034\SpectrumInnerWidth\relax}>{\centering\arraybackslash}p{\dimexpr.034\SpectrumInnerWidth\relax}>{\centering\arraybackslash}p{\dimexpr.034\SpectrumInnerWidth\relax}|>{\centering\arraybackslash}p{\dimexpr.12\SpectrumInnerWidth\relax}|>{\centering\arraybackslash}p{\dimexpr.0425\SpectrumInnerWidth\relax}>{\centering\arraybackslash}p{\dimexpr.0425\SpectrumInnerWidth\relax}>{\centering\arraybackslash}p{\dimexpr.0425\SpectrumInnerWidth\relax}>{\centering\arraybackslash}p{\dimexpr.0425\SpectrumInnerWidth\relax}|>{\centering\arraybackslash}p{\dimexpr.034\SpectrumInnerWidth\relax}|}
\caption{Hidden-sector states.\label{tab:trip_hidden_and_H}}\\
\hline
\textbf{Sector} & \textbf{Name} & $SU(3)_C\!\times\!SU(2)_L$ & $Q_C$ & $Q_L$ & $U_1$ & $U_2$ & $U_3$ & $U_4$ & $U_5$ & $U_6$ & $SU(2)_H^4$ & $U_7$ & $U_8$ & $U_9$ & $U_{10}$ & $Q_A$ \\
\hline
\endfirsthead
\caption[]{Hidden-sector states (continued).}\\
\hline
\textbf{Sector} & \textbf{Name} & $SU(3)_C\!\times\!SU(2)_L$ & $Q_C$ & $Q_L$ & $U_1$ & $U_2$ & $U_3$ & $U_4$ & $U_5$ & $U_6$ & $SU(2)_H^4$ & $U_7$ & $U_8$ & $U_9$ & $U_{10}$ & $Q_A$ \\
\hline
\endhead
\hline\multicolumn{17}{r}{\emph{Continued on next page}}\\
\endfoot
\hline
\endlastfoot
$b_1+2\gamma\,(+\zeta)$ & $H_{45}$ & $(\mathbf{1},\mathbf{1})$ & $\phantom{-}0$ & $\phantom{-}0$ & $\phantom{-}0$ & $\phantom{-}\frac{1}{2}$ & $\phantom{-}\frac{1}{2}$ & $\phantom{-}\frac{1}{2}$ & $\phantom{-}0$ & $\phantom{-}0$ & $(1,1,2,2)$ & $\phantom{-}0$ & $\phantom{-}0$ & $\phantom{-}0$ & $\phantom{-}0$  & $\phantom{-}\frac{5}{2}$ \\
 & $H_{46}$ & $(\mathbf{1},\mathbf{1})$ & $\phantom{-}0$ & $\phantom{-}0$ & $\phantom{-}0$ & $\phantom{-}\frac{1}{2}$ & $\phantom{-}\frac{1}{2}$ & $\phantom{-}\frac{1}{2}$ & $\phantom{-}0$ & $\phantom{-}0$ & $(1,1,2,2)$ & $\phantom{-}0$ & $\phantom{-}0$ & $\phantom{-}0$ & $\phantom{-}0$  & $\phantom{-}\frac{5}{2}$ \\
 & $H_{47}$ & $(\mathbf{1},\mathbf{1})$ & $\phantom{-}0$ & $\phantom{-}0$ & $\phantom{-}0$ & $\phantom{-}\frac{1}{2}$ & $\phantom{-}\frac{1}{2}$ & $\phantom{-}\frac{1}{2}$ & $\phantom{-}0$ & $\phantom{-}0$ & $(1,1,1,1)$ & $\phantom{-}1$ & $\phantom{-}1$ & $\phantom{-}0$ & $\phantom{-}0$  & $\phantom{-}\frac{5}{2}$ \\
 & $H_{48}$ & $(\mathbf{1},\mathbf{1})$ & $\phantom{-}0$ & $\phantom{-}0$ & $\phantom{-}0$ & $\phantom{-}\frac{1}{2}$ & $\phantom{-}\frac{1}{2}$ & $\phantom{-}\frac{1}{2}$ & $\phantom{-}0$ & $\phantom{-}0$ & $(1,1,1,1)$ & $-1$ & $-1$ & $\phantom{-}0$ & $\phantom{-}0$  & $\phantom{-}\frac{5}{2}$ \\
 & $H_{49}$ & $(\mathbf{1},\mathbf{1})$ & $\phantom{-}0$ & $\phantom{-}0$ & $\phantom{-}0$ & $\phantom{-}\frac{1}{2}$ & $\phantom{-}\frac{1}{2}$ & $-\frac{1}{2}$ & $\phantom{-}0$ & $\phantom{-}0$ & $(2,2,1,1)$ & $\phantom{-}0$ & $\phantom{-}0$ & $\phantom{-}0$ & $\phantom{-}0$  & $\phantom{-}\frac{3}{2}$ \\
 & $H_{50}$ & $(\mathbf{1},\mathbf{1})$ & $\phantom{-}0$ & $\phantom{-}0$ & $\phantom{-}0$ & $\phantom{-}\frac{1}{2}$ & $\phantom{-}\frac{1}{2}$ & $-\frac{1}{2}$ & $\phantom{-}0$ & $\phantom{-}0$ & $(2,2,1,1)$ & $\phantom{-}0$ & $\phantom{-}0$ & $\phantom{-}0$ & $\phantom{-}0$  & $\phantom{-}\frac{3}{2}$ \\
\end{longtable}
\endgroup

\newpage
\printbibliography

@article{construction,
    author = "Faraggi, Alon E.",
    title = "{Construction of realistic standard - like models in the free fermionic superstring formulation}",
    eprint = "hep-th/9208024",
    archivePrefix = "arXiv",
    reportNumber = "WIS-92-16-PH",
    doi = "10.1016/0550-3213(92)90160-D",
    journal = "Nucl. Phys. B",
    volume = "387",
    pages = "239--262",
    year = "1992"
}

@article{ADS1987,
    author = "Atick, Joseph J. and Dixon, Lance J. and Sen, Ashoke",
    title = "{String Calculation of Fayet-Iliopoulos d Terms in Arbitrary Supersymmetric Compactifications}",
    reportNumber = "SLAC-PUB-4235",
    doi = "10.1016/0550-3213(87)90639-0",
    journal = "Nucl. Phys. B",
    volume = "292",
    pages = "109--149",
    year = "1987"
}

@article{DSW1987,
    author = "Dine, Michael and Seiberg, N. and Witten, Edward",
    title = "{Fayet-Iliopoulos Terms in String Theory}",
    reportNumber = "Print-87-0080 (IAS,PRINCETON), IASSNS-HEP-87/1",
    doi = "10.1016/0550-3213(87)90395-6",
    journal = "Nucl. Phys. B",
    volume = "289",
    pages = "589--598",
    year = "1987"
}

@article{PDG2020,
    author = "Zyla, P. A. and others",
    collaboration = "Particle Data Group",
    title = "{Review of Particle Physics}",
    doi = "10.1093/ptep/ptaa104",
    journal = "PTEP",
    volume = "2020",
    number = "8",
    pages = "083C01",
    year = "2020"
}

@article{Barr,
    author = "Barr, Stephen M.",
    title = "{Solving the Strong CP Problem Without the Peccei-Quinn Symmetry}",
    reportNumber = "DOE-ER-40048-08 P4",
    doi = "10.1103/PhysRevLett.53.329",
    journal = "Phys. Rev. Lett.",
    volume = "53",
    pages = "329",
    year = "1984"
}

@article{Nelson,
    author = "Nelson, Ann E.",
    title = "{Naturally Weak CP Violation}",
    reportNumber = "HUTP-83/A080",
    doi = "10.1016/0370-2693(84)92025-2",
    journal = "Phys. Lett. B",
    volume = "136",
    pages = "387--391",
    year = "1984"
}

@article{IJMP1997,
    author = "Faraggi, Alon E.",
    title = "{Toward the classification of the realistic free fermionic models}",
    eprint = "hep-th/9708112",
    archivePrefix = "arXiv",
    reportNumber = "UFIFT-HEP-97-23",
    doi = "10.1142/S0217751X99000841",
    journal = "Int. J. Mod. Phys. A",
    volume = "14",
    pages = "1663--1702",
    year = "1999"
}

@article{LN1990,
    author = "Lopez, Jorge L. and Nanopoulos, Dimitri V.",
    title = "{Can an Anomalous U(1) Solve the Strong {CP} Problem?}",
    reportNumber = "CTP-TAMU-14-90",
    doi = "10.1016/0370-2693(90)90173-4",
    journal = "Phys. Lett. B",
    volume = "245",
    pages = "111--116",
    year = "1990"
}

@article{FR2,
    author = "Florakis, Ioannis and Rizos, John Ioannis",
    title = "{Free Fermionic Constructions of Heterotic Strings}",
    eprint = "2407.07034",
    archivePrefix = "arXiv",
    primaryClass = "hep-th",
    doi = "10.1007/978-981-19-3079-9_112-1",
    journal = " ",
    year = "2024"
}

@article{FSPreview,
    author = "Faraggi, Alon E.",
    title = "{String Phenomenology: Past, Present and Future Perspectives}",
    eprint = "1404.5180",
    archivePrefix = "arXiv",
    primaryClass = "hep-th",
    reportNumber = "LTH-1001",
    doi = "10.3390/galaxies2020223",
    journal = "Galaxies",
    volume = "2",
    pages = "223--258",
    year = "2014"
}

@article{FR1,
    author = "Florakis, Ioannis and Rizos, John",
    title = "{From free-fermionic constructions to orbifolds and back}",
    eprint = "2310.10438",
    archivePrefix = "arXiv",
    primaryClass = "hep-th",
    doi = "10.1007/JHEP01(2024)151",
    journal = "JHEP",
    volume = "01",
    pages = "151",
    year = "2024"
}

@article{AFGNM,
    author = "Athanasopoulos, P. and Faraggi, A. E. and Groot Nibbelink, S. and Mehta, V. M.",
    title = "{Heterotic free fermionic and symmetric toroidal orbifold models}",
    eprint = "1602.03082",
    archivePrefix = "arXiv",
    primaryClass = "hep-th",
    reportNumber = "LMU-ASC-08-16, LTH-1076",
    doi = "10.1007/JHEP04(2016)038",
    journal = "JHEP",
    volume = "04",
    pages = "038",
    year = "2016"
}

@article{FRSSLM,
    author = "Faraggi, Alon E. and Rizos, John and Sonmez, Hasan",
    title = "{Classification of standard-like heterotic-string vacua}",
    eprint = "1709.08229",
    archivePrefix = "arXiv",
    primaryClass = "hep-th",
    reportNumber = "LTH-1142, LTH 1142",
    doi = "10.1016/j.nuclphysb.2017.12.006",
    journal = "Nucl. Phys. B",
    volume = "927",
    pages = "1--34",
    year = "2018"
}

@article{FMPSU5,
    author = "Faraggi, Alon E. and Matyas, Viktor G. and Percival, Benjamin",
    title = "{Towards classification of N=1 and N=0 flipped SU(5) asymmetric Z2{\texttimes}Z2 heterotic string orbifolds}",
    eprint = "2202.04507",
    archivePrefix = "arXiv",
    primaryClass = "hep-th",
    reportNumber = "LTH-1292",
    doi = "10.1103/PhysRevD.106.026011",
    journal = "Phys. Rev. D",
    volume = "106",
    number = "2",
    pages = "026011",
    year = "2022"
}

@article{FRSSU5,
    author = "Faraggi, Alon and Rizos, John and Sonmez, Hasan",
    title = "{Classification of Flipped SU(5) Heterotic-String Vacua}",
    eprint = "1403.4107",
    archivePrefix = "arXiv",
    primaryClass = "hep-ph",
    reportNumber = "LTH-999",
    doi = "10.1016/j.nuclphysb.2014.06.025",
    journal = "Nucl. Phys. B",
    volume = "886",
    pages = "202--242",
    year = "2014"
}

@article{NONSUSYPS,
    author = "Faraggi, Alon E. and Matyas, Viktor G. and Percival, Benjamin",
    title = "{Classification of nonsupersymmetric Pati-Salam heterotic string models}",
    eprint = "2011.04113",
    archivePrefix = "arXiv",
    primaryClass = "hep-th",
    reportNumber = "LTH-1245",
    doi = "10.1103/PhysRevD.104.046002",
    journal = "Phys. Rev. D",
    volume = "104",
    number = "4",
    pages = "046002",
    year = "2021"
}

@article{ACFKR,
    author = "Assel, Benjamin and Christodoulides, Kyriakos and Faraggi, Alon E. and Kounnas, Costas and Rizos, John",
    title = "{Classification of Heterotic Pati-Salam Models}",
    eprint = "1007.2268",
    archivePrefix = "arXiv",
    primaryClass = "hep-th",
    reportNumber = "LPTENS10-26, LTH-878",
    doi = "10.1016/j.nuclphysb.2010.11.011",
    journal = "Nucl. Phys. B",
    volume = "844",
    pages = "365--396",
    year = "2011"
}

@article{FKR2,
    author = "Faraggi, Alon E. and Kounnas, Costas and Rizos, John",
    title = "{Spinor-Vector Duality in fermionic Z(2) X Z(2) heterotic orbifold models}",
    eprint = "hep-th/0611251",
    archivePrefix = "arXiv",
    reportNumber = "LPTENS-06-55, LTH-715",
    doi = "10.1016/j.nuclphysb.2007.03.029",
    journal = "Nucl. Phys. B",
    volume = "774",
    pages = "208--231",
    year = "2007"
}

@article{FKR1,
    author = "Faraggi, Alon E. and Kounnas, Costas and Rizos, John",
    title = "{Chiral family classification of fermionic Z(2) x Z(2) heterotic orbifold models}",
    eprint = "hep-th/0606144",
    archivePrefix = "arXiv",
    reportNumber = "LPTENS-06-22, LTH-700",
    doi = "10.1016/j.physletb.2006.09.071",
    journal = "Phys. Lett. B",
    volume = "648",
    pages = "84--89",
    year = "2007"
}

@article{lrs,
    author = "Cleaver, Gerald B. and Faraggi, Alon E. and Savage, Christopher",
    title = "{Left-right symmetric heterotic string derived models}",
    eprint = "hep-ph/0006331",
    archivePrefix = "arXiv",
    reportNumber = "ACT-09-00, CTP-TAMU-15-00, TPI-MINN-00-34, UMN-TH-1912-00, OUTP-00-28-P",
    doi = "10.1103/PhysRevD.63.066001",
    journal = "Phys. Rev. D",
    volume = "63",
    pages = "066001",
    year = "2001"
}

@article{alr,
    author = "Antoniadis, Ignatios and Leontaris, G. K. and Rizos, J.",
    title = "{A Three generation SU(4) x O(4) string model}",
    reportNumber = "EP-CPTH-A972-0590, IOA-240-90",
    doi = "10.1016/0370-2693(90)90127-R",
    journal = "Phys. Lett. B",
    volume = "245",
    pages = "161--168",
    year = "1990"
}

@article{fsu5,
    author = "Antoniadis, Ignatios and Ellis, John R. and Hagelin, J. S. and Nanopoulos, Dimitri V.",
    title = "{The Flipped SU(5) x U(1) String Model Revamped}",
    reportNumber = "CERN-TH-5442-89, CTP-TAMU-37-89, MIU-THP-89-42",
    doi = "10.1016/0370-2693(89)90115-9",
    journal = "Phys. Lett. B",
    volume = "231",
    pages = "65--74",
    year = "1989"
}

@article{nooij,
    author = "Faraggi, A. E. and Kounnas, C. and Nooij, S. E. M. and Rizos, J.",
    title = "{Classification of the chiral Z(2) x Z(2) fermionic models in the heterotic superstring}",
    eprint = "hep-th/0403058",
    archivePrefix = "arXiv",
    reportNumber = "OUTP-03-30P, LPTENS-03-36",
    doi = "10.1016/j.nuclphysb.2004.06.030",
    journal = "Nucl. Phys. B",
    volume = "695",
    pages = "41--72",
    year = "2004"
}

@article{KLT,
    author = "Kawai, Hikaru and Lewellen, David C. and Tye, S. H. Henry",
    editor = "DeTar, Carleton E. and Ball, J.",
    title = "{Construction of Four-Dimensional Fermionic String Models}",
    reportNumber = "CLNS-86/734",
    doi = "10.1103/PhysRevLett.57.1832",
    journal = "Phys. Rev. Lett.",
    volume = "57",
    pages = "1832",
    year = "1986",
    note = "[Erratum: Phys.Rev.Lett. 58, 429 (1987)]"
}

@article{heterotic,
    author = "Gross, David J. and Harvey, Jeffrey A. and Martinec, Emil J. and Rohm, Ryan",
    title = "{The Heterotic String}",
    reportNumber = "PRINT-85-0029 (PRINCETON)",
    doi = "10.1103/PhysRevLett.54.502",
    journal = "Phys. Rev. Lett.",
    volume = "54",
    pages = "502--505",
    year = "1985"
}

@article{CHSW,
    author = "Candelas, P. and Horowitz, Gary T. and Strominger, Andrew and Witten, Edward",
    title = "{Vacuum configurations for superstrings}",
    reportNumber = "NSF-ITP-84-170",
    doi = "10.1016/0550-3213(85)90602-9",
    journal = "Nucl. Phys. B",
    volume = "258",
    pages = "46--74",
    year = "1985"
}

@article{Choi:1985bz,
    author = "Choi, Kiwoon and Kim, Jihn E.",
    title = "{Compactification and Axions in E(8) x E(8)-prime Superstring Models}",
    reportNumber = "SNUHE 85/10",
    doi = "10.1016/0370-2693(85)90693-8",
    journal = "Phys. Lett. B",
    volume = "165",
    pages = "71--75",
    year = "1985"
}

@article{Svrcek:2006yi,
    author = "Svrcek, Peter and Witten, Edward",
    title = "{Axions In String Theory}",
    eprint = "hep-th/0605206",
    archivePrefix = "arXiv",
    reportNumber = "SLAC-PUB-11894",
    doi = "10.1088/1126-6708/2006/06/051",
    journal = "JHEP",
    volume = "06",
    pages = "051",
    year = "2006"
}

@article{Graham:2015ouw,
    author = "Graham, Peter W. and Irastorza, Igor G. and Lamoreaux, Steven K. and Lindner, Axel and van Bibber, Karl A.",
    title = "{Experimental Searches for the Axion and Axion-Like Particles}",
    eprint = "1602.00039",
    archivePrefix = "arXiv",
    primaryClass = "hep-ex",
    doi = "10.1146/annurev-nucl-102014-022120",
    journal = "Ann. Rev. Nucl. Part. Sci.",
    volume = "65",
    pages = "485--514",
    year = "2015"
}

@article{Dine:1982ah,
    author = "Dine, Michael and Fischler, Willy",
    editor = "Srednicki, M. A.",
    title = "{The Not So Harmless Axion}",
    reportNumber = "UPR-0201T",
    doi = "10.1016/0370-2693(83)90639-1",
    journal = "Phys. Lett. B",
    volume = "120",
    pages = "137--141",
    year = "1983"
}

@article{Abbott:1982af,
    author = "Abbott, L. F. and Sikivie, P.",
    editor = "Srednicki, M. A.",
    title = "{A Cosmological Bound on the Invisible Axion}",
    reportNumber = "PRINT-82-0695 (BRANDEIS)",
    doi = "10.1016/0370-2693(83)90638-X",
    journal = "Phys. Lett. B",
    volume = "120",
    pages = "133--136",
    year = "1983"
}

@article{Preskill:1982cy,
    author = "Preskill, John and Wise, Mark B. and Wilczek, Frank",
    editor = "Srednicki, M. A.",
    title = "{Cosmology of the Invisible Axion}",
    reportNumber = "HUTP-82-A048, NSF-ITP-82-103",
    doi = "10.1016/0370-2693(83)90637-8",
    journal = "Phys. Lett. B",
    volume = "120",
    pages = "127--132",
    year = "1983"
}

@article{Weinberg:1977ma,
    author = "Weinberg, Steven",
    title = "{A New Light Boson?}",
    reportNumber = "HUTP-77/A074",
    doi = "10.1103/PhysRevLett.40.223",
    journal = "Phys. Rev. Lett.",
    volume = "40",
    pages = "223--226",
    year = "1978"
}

@article{Wilczek:1977pj,
    author = "Wilczek, Frank",
    title = "{Problem of Strong  $P$  and  $T$  Invariance in the Presence of Instantons}",
    reportNumber = "Print-77-0939 (COLUMBIA)",
    doi = "10.1103/PhysRevLett.40.279",
    journal = "Phys. Rev. Lett.",
    volume = "40",
    pages = "279--282",
    year = "1978"
}

@article{CPProblem:CP,
    author = "Peccei, R. D. and Quinn, Helen R.",
    title = "{CP Conservation in the Presence of Instantons}",
    reportNumber = "ITP-568-STANFORD",
    doi = "10.1103/PhysRevLett.38.1440",
    journal = "Phys. Rev. Lett.",
    volume = "38",
    pages = "1440--1443",
    year = "1977"
}

@article{Halyo:Axions,
    author = "Halyo, Edi",
    title = "{Can the axions of standard - like superstring models solve the strong CP problem?}",
    eprint = "hep-ph/9308211",
    archivePrefix = "arXiv",
    reportNumber = "WIS-93-66-PH",
    doi = "10.1016/0370-2693(93)90460-Y",
    journal = "Phys. Lett. B",
    volume = "318",
    pages = "597--603",
    year = "1993"
}

@article{Faraggi:Standard_Like,
    author = "Faraggi, Alon E. and Nanopoulos, Dimitri V. and Yuan, Ka-jia",
    title = "{A Standard Like Model in the 4D Free Fermionic String Formulation}",
    reportNumber = "CTP-TAMU-55-89",
    doi = "10.1016/0550-3213(90)90498-3",
    journal = "Nucl. Phys. B",
    volume = "335",
    pages = "347--362",
    year = "1990"
}

@article{Ferrara:1987jr,
    author = "Ferrara, Sergio and Girardello, Luciano and Kounnas, Costas and Porrati, Massimo",
    title = "{The Effective Interactions of Chiral Families in Four-dimensional Superstrings}",
    reportNumber = "LBL-23335, UCLA/87/TEP/11, UCB/PTH/87/18, CERN-TH-4734/87",
    doi = "10.1016/0370-2693(87)91066-5",
    journal = "Phys. Lett. B",
    volume = "194",
    pages = "358--365",
    year = "1987"
}

@article{Antoniadis:1987tv,
    author = "Antoniadis, Ignatios and Ellis, John R. and Hagelin, J. S. and Nanopoulos, Dimitri V.",
    title = "{GUT Model Building with Fermionic Four-Dimensional Strings}",
    reportNumber = "SLAC-PUB-4499, CERN-TH-4931/87, MAD/TH/87-30",
    doi = "10.1016/0370-2693(88)90978-1",
    journal = "Phys. Lett. B",
    volume = "205",
    pages = "459--465",
    year = "1988"
}

@article{NAHE2,
	author = {Faraggi, Alon E. and Nanopoulos, Dimitri V.},
	doi = {10.1103/PhysRevD.48.3288},
	journal = {Phys. Rev. D},
	pages = {3288--3296},
	title = {Naturalness of three generations in free fermionic Z(2)-n x Z(4) string models},
	volume = {48},
	year = {1993}}

@article{PS-Class,
  title = {Classification of Pati-Salam asymmetric ${\mathbb{Z}}_{2}\ifmmode\times\else\texttimes\fi{}{\mathbb{Z}}_{2}$ heterotic string orbifolds},
  author = {Detraux, Luke A. and Faraggi, Alon E. and Percival, Benjamin},
  journal = {Phys. Rev. D},
  volume = {114},
  issue = {2},
  pages = {026002},
  numpages = {43},
  year = {2026},
  month = {Jul},
  publisher = {American Physical Society},
  doi = {10.1103/75l9-nzd6},
  url = {https://link.aps.org/doi/10.1103/75l9-nzd6}
}

@article{Faraggi1994b,
	archiveprefix = {arXiv},
	arxivid = {hep-ph/9403312},
	author = {Faraggi, Alon E.},
	doi = {10.1016/0550-3213(94)90194-5},
	eprint = {9403312},
	issn = {05503213},
	journal = {Nucl. Phys.},
	pages = {19},
	primaryclass = {hep-ph},
	title = {{Proton stability in superstring derived models}},
	url = {http://linkinghub.elsevier.com/retrieve/pii/0550321394901945 http://arxiv.org/abs/hep-ph/9403312},
	volume = {B428},
	year = {1994}}

@article{Faraggi2001a,
	archiveprefix = {arXiv},
	author = {Faraggi, Alon E.},
	doi = {10.1016/S0370-2693(01)01165-0},
	eprint = {hep-ph/0107094},
	journal = {Phys. Lett.},
	pages = {337-344},
	primaryclass = {hep-ph},
	reportnumber = {OUTP-00-34P},
	title = {{Doublet triplet splitting in realistic heterotic string derived models}},
	volume = {B520},
	year = {2001}}

@article{cfr,
	author = {Kyriakos Christodoulides and Alon E. Faraggi and John Rizos},
	doi = {https://doi.org/10.1016/j.physletb.2011.06.051},
	issn = {0370-2693},
	journal = {Physics Letters B},
	number = {1},
	pages = {81-89},
	title = {Top quark mass in exophobic Pati--Salam heterotic string model},
	volume = {702},
	year = {2011}}

@article{CLEAVER1999135,
title = {String derived MSSM and M-theory unification},
journal = {Physics Letters B},
volume = {455},
number = {1},
pages = {135-146},
year = {1999},
issn = {0370-2693},
doi = {https://doi.org/10.1016/S0370-2693(99)00413-X},
url = {https://www.sciencedirect.com/science/article/pii/S037026939900413X},
author = {G.B. Cleaver and A.E. Faraggi and D.V. Nanopoulos}
}

@article{masslessupquark,
  title = {Evading the axion without massless quarks},
  author = {Pakvasa, Sandip and Sugawara, Hirotaka},
  journal = {Phys. Rev. D},
  volume = {19},
  issue = {7},
  pages = {2225--2226},
  numpages = {0},
  year = {1979},
  month = {Apr},
  publisher = {American Physical Society},
  doi = {10.1103/PhysRevD.19.2225},
  url = {https://link.aps.org/doi/10.1103/PhysRevD.19.2225}
}

@article{CHOIHARMFUL,
title = {Harmful axions in superstring models},
journal = {Physics Letters B},
volume = {154},
number = {5},
pages = {393-396},
year = {1985},
issn = {0370-2693},
doi = {https://doi.org/10.1016/0370-2693(85)90416-2},
url = {https://www.sciencedirect.com/science/article/pii/0370269385904162},
author = {Kiwoon Choi and Jihn E. Kim}
}

@misc{kim2017thooft,
      title={'t Hooft mechanism, anomalous gauge U(1), and "invisible" axion from string}, 
      author={Jihn E. Kim},
      year={2017},
      eprint={1710.08454},
      archivePrefix={arXiv},
      primaryClass={hep-ph},
      url={https://arxiv.org/abs/1710.08454}, 
}

@article{FARAGGI_SL_NEW,
title = {A new standard-like model in the four dimensional free fermionic string formulation},
journal = {Physics Letters B},
volume = {278},
number = {1},
pages = {131-139},
year = {1992},
issn = {0370-2693},
doi = {https://doi.org/10.1016/0370-2693(92)90723-H},
url = {https://www.sciencedirect.com/science/article/pii/037026939290723H},
author = {Alon E. Faraggi}
}

@article{Abel:2020,
    author = "Abel, C. and others",
    title = "{Measurement of the Permanent Electric Dipole Moment of the Neutron}",
    eprint = "2001.11966",
    archivePrefix = "arXiv",
    primaryClass = "hep-ex",
    doi = "10.1103/PhysRevLett.124.081803",
    journal = "Phys. Rev. Lett.",
    volume = "124",
    number = "8",
    pages = "081803",
    year = "2020"
}

@article{Bazavov:2018,
    author = "Bazavov, A. and others",
    collaboration = "Fermilab Lattice, MILC, TUMQCD",
    title = "{Up-, down-, strange-, charm-, and bottom-quark masses from four-flavor lattice QCD}",
    eprint = "1802.04248",
    archivePrefix = "arXiv",
    primaryClass = "hep-lat",
    reportNumber = "FERMILAB-PUB-17-492-T, TUM-EFT-107-18, FERMILAB-PUB-17/492-T, TUM-EFT 107/18",
    doi = "10.1103/PhysRevD.98.054517",
    journal = "Phys. Rev. D",
    volume = "98",
    number = "5",
    pages = "054517",
    year = "2018"
}

@article{ABK,
title = {Four-dimensional superstrings},
journal = {Nuclear Physics B},
volume = {289},
pages = {87-108},
year = {1987},
issn = {0550-3213},
doi = {https://doi.org/10.1016/0550-3213(87)90372-5},

author = {I. Antoniadis and C.P. Bachas and C. Kounnas}
}

@article{Peccei:2006,
    author = "Peccei, R. D.",
    editor = "Kuster, Markus and Raffelt, Georg and Beltran, Berta",
    title = "{The Strong CP problem and axions}",
    eprint = "hep-ph/0607268",
    archivePrefix = "arXiv",
    doi = "10.1007/978-3-540-73518-2_1",
    journal = "Lect. Notes Phys.",
    volume = "741",
    pages = "3--17",
    year = "2008"
}

\end{document}